\documentclass[nonacm, manuscript,screen]{acmart}

\usepackage{longtable}
\usepackage{capt-of}
\usepackage{balance,bm}
\usepackage{color, colortbl, xcolor}
\definecolor{LightGray}{gray}{0.97}
\usepackage{pgfplots}
\usepackage{xcolor}
\usepackage{url}
\usepackage{makecell}

\usepackage{subcaption}
\usepackage{booktabs} % For formal tables
\usepackage{graphicx}
\usepackage{textcomp}
\usepackage{color,soul}
\usepackage{bm}
\usepackage{multirow}
\usepackage{wrapfig}
\usepackage{balance}
\usepackage{graphicx}  %Required
\usepackage{enumitem}

\usepackage{colortbl}
\usepackage{arydshln}
\usepackage [english]{babel}
\usepackage [autostyle, english = american]{csquotes}
\definecolor{linkColor}{RGB}{6,125,233}
\definecolor{green}{rgb}{0.0, 0.65, 0.31}
\definecolor{bleudefrance}{rgb}{0.19, 0.55, 0.91}
\definecolor{ceruleanblue}{rgb}{0.16, 0.32, 0.75}
\definecolor{grey}{HTML}{969696}
\definecolor{violet}{HTML}{756bb1}
\definecolor{dgrey}{HTML}{01665e}
\definecolor{lgrey}{HTML}{5ab4ac}
\definecolor{dgreen}{HTML}{005a32}
\definecolor{purple}{HTML}{ae017e}

\definecolor{editCol}{HTML}{000000}
\definecolor{maskCol}{HTML}{c51b7d}
\definecolor{lrColor}{HTML}{8856a7}
\definecolor{trColor}{HTML}{d01c8b}
\definecolor{ctColor}{HTML}{4dac26}
\definecolor{brickred}{HTML}{f03b20}
\definecolor{improveCol}{HTML}{253494}
\definecolor{worsenCol}{HTML}{d7191c}
\definecolor{DarkBlue}{HTML}{00008B}
\definecolor{mscolor}{HTML}{01665e}
\definecolor{nmscolor}{HTML}{bf812d}
\definecolor{lgreen}{HTML}{ccece6}
\definecolor{dolive}{HTML}{308014}

\definecolor{lrColor}{HTML}{8856a7}
\definecolor{trColor}{HTML}{d01c8b}
\definecolor{ctColor}{HTML}{4dac26}
\definecolor{brickred}{HTML}{f03b20}
\definecolor{improveCol}{HTML}{253494}
\definecolor{worsenCol}{HTML}{d7191c}
\definecolor{lgreen}{HTML}{e0f3db}
\definecolor{dpink}{HTML}{CD1076}
\definecolor{pink}{HTML}{FED2D2}
\definecolor{soothinggreen}{HTML}{4dac26}
\definecolor{darkred}{HTML}{8B0000}

\definecolor{dblue}{HTML}{104E8B}
\definecolor{violet}{HTML}{8A2BE2}
\definecolor{mscolor}{HTML}{01665e}
\definecolor{nmscolor}{HTML}{d8b365}
\definecolor{deepgrey}{HTML}{525252}
\definecolor{dslate}{HTML}{2F4F4F}
\definecolor{dolive}{HTML}{556B2F}
\definecolor{teal}{HTML}{388E8E}
\definecolor{mscolor}{HTML}{01665e}
\definecolor{nmscolor}{HTML}{d8b365}

\definecolor{aicolor}{HTML}{018571}
\definecolor{occolor}{HTML}{ff7799}

\definecolor{srcolor}{HTML}{e34a33}
\definecolor{smcolor}{HTML}{253494}
\definecolor{srsmcolor}{HTML}{7fcdbb}
\definecolor{bothcolor}{HTML}{fe9929}
\definecolor{onecolor}{HTML}{018571}
\definecolor{marroon}{HTML}{881c1c}

\usepackage{mathtools}

\usepackage{amsmath}
\usepackage{array}
\usepackage{xcolor}
\usepackage{arydshln}
\usepackage{siunitx}
\colorlet{tablerowcolor4}{gray!50} % Table row separator colour = 

\newcommand*{\textlabel}[2]{%
  \edef\@currentlabel{#1}% Set target label
  \phantomsection% Correct hyper reference link
  #1\label{#2}% Print and store label
}

\colorlet{tableheadcolor}{gray!25} % Table header colour = 25% gray
\colorlet{tablerowcolor}{gray!15} % Table row separator colour = 
\colorlet{tablerowcolor2}{gray!45} % Table row separator colour = 
\colorlet{tablerowcolor3}{gray!25} % Table row separator colour = 10% gray

\newcommand{\rowcollight}{\rowcolor{LightGray}} %
\usepackage{capt-of}
\usepackage{balance,bm}
\usepackage{color, colortbl, xcolor}

\usepackage{booktabs}  
\usepackage{url}
\usepackage{hyperref}
\hypersetup{
    colorlinks=true,
}
\usepackage{colortbl}
\usepackage{arydshln}
\usepackage [english]{babel}
\usepackage [autostyle, english = american]{csquotes}
\definecolor{linkColor}{RGB}{6,125,233}
\definecolor{green}{rgb}{0.0, 0.65, 0.31}
\definecolor{bleudefrance}{rgb}{0.19, 0.55, 0.91}
\definecolor{ceruleanblue}{rgb}{0.16, 0.32, 0.75}
\definecolor{grey}{HTML}{969696}
\definecolor{violet}{HTML}{756bb1}
\definecolor{dgrey}{HTML}{01665e}
\definecolor{lgrey}{HTML}{5ab4ac}
\definecolor{dgreen}{HTML}{005a32}
\definecolor{purple}{HTML}{ae017e}

\definecolor{maskCol}{HTML}{c51b7d}
\definecolor{lrColor}{HTML}{8856a7}
\definecolor{trColor}{HTML}{d01c8b}
\definecolor{ctColor}{HTML}{4dac26}
\definecolor{brickred}{HTML}{f03b20}
\definecolor{improveCol}{HTML}{253494}
\definecolor{worsenCol}{HTML}{d7191c}
\definecolor{DarkBlue}{HTML}{00008B}
\definecolor{mscolor}{HTML}{01665e}
\definecolor{nmscolor}{HTML}{bf812d}
\definecolor{lgreen}{HTML}{ccece6}
\definecolor{dolive}{HTML}{308014}

\definecolor{maskCol}{HTML}{c51b7d}
\definecolor{lrColor}{HTML}{8856a7}
\definecolor{trColor}{HTML}{d01c8b}
\definecolor{ctColor}{HTML}{4dac26}
\definecolor{brickred}{HTML}{f03b20}
\definecolor{improveCol}{HTML}{253494}
\definecolor{worsenCol}{HTML}{d7191c}
\definecolor{lgreen}{HTML}{e0f3db}
\definecolor{dpink}{HTML}{CD1076}
\definecolor{pink}{HTML}{FED2D2}
\definecolor{soothinggreen}{HTML}{4dac26}
\definecolor{darkred}{HTML}{8B0000}

\definecolor{dblue}{HTML}{104E8B}
\definecolor{violet}{HTML}{8A2BE2}
\definecolor{mscolor}{HTML}{01665e}
\definecolor{nmscolor}{HTML}{d8b365}
\definecolor{deepgrey}{HTML}{525252}
\definecolor{dslate}{HTML}{2F4F4F}
\definecolor{dolive}{HTML}{556B2F}
\definecolor{teal}{HTML}{388E8E}
\definecolor{mscolor}{HTML}{01665e}
\definecolor{nmscolor}{HTML}{d8b365}

\definecolor{aicolor}{HTML}{018571}
\definecolor{occolor}{HTML}{ff7799}

\definecolor{srcolor}{HTML}{e34a33}
\definecolor{smcolor}{HTML}{253494}
\definecolor{srsmcolor}{HTML}{7fcdbb}
\definecolor{bothcolor}{HTML}{fe9929}
\definecolor{onecolor}{HTML}{018571}
\definecolor{marroon}{HTML}{881c1c}

\usepackage{mathtools}

\usepackage{amsmath}
\usepackage{array}
\usepackage{xcolor}
\usepackage{arydshln}
\usepackage{siunitx}
\colorlet{tablerowcolor4}{gray!50} % Table row separator colour = 

\usepackage{tcolorbox}

\colorlet{tableheadcolor}{gray!25} % Table header colour = 25% gray
\colorlet{tablerowcolor}{gray!15} % Table row separator colour = 
\colorlet{tablerowcolor2}{gray!45} % Table row separator colour = 
\colorlet{tablerowcolor3}{gray!25} % Table row separator colour = 10% gray

\newif{\ifhidecomments}
  \hidecommentsfalse 
\ifhidecomments
    \newcommand{\dongwhi}[1]{}
    \newcommand{\koustuv}[1]{}
    \newcommand{\shyama}[1]{}
\else
    \newcommand{\dongwhi}[1]{\textbf{\small\sffamily{\textcolor{DarkBlue}{[#1 -- Dong Whi]}}}}
    \newcommand{\koustuv}[1]{\textbf{\small\sffamily{\textcolor{dolive}{[#1 -- Koustuv]}}}}
    \newcommand{\shyama}[1]{\textbf{\small\sffamily{\textcolor{marroon}{[#1 -- Shyama]}}}}
  \fi
\newif\ifhighlightedits
\highlighteditstrue      % highlighted version (blue)
\ifhighlightedits
    \newcommand{\edit}[1]{{\textcolor{editCol}{#1}}}
\else
    \newcommand{\edit}[1]{#1}
\fi

\renewcommand{\textrightarrow}{$\rightarrow$}

\colorlet{tableheadcolor}{gray!25} % Table header colour = 25% gray
\colorlet{tablerowcolor}{gray!5} % Table row separator colour = 10% gray

\definecolor{neutralCol}{HTML}{dd1c77}
\definecolor{neutralGreen}{HTML}{31a354}
\definecolor{NewBlue}{HTML}{1879ba}
\definecolor{bleudefrance}{rgb}{0.19, 0.55, 0.91}  
\definecolor{AfTrColor}{HTML}{0868ac}  
\definecolor{BfTrColor}{HTML}{a8ddb5}  

\definecolor{AfCtColor}{HTML}{b10026}  
\definecolor{BfCtColor}{HTML}{fd8d3c}

\graphicspath{ {figures/} }

\AtBeginDocument{%
  }

\setcopyright{none}
\renewcommand\footnotetextcopyrightpermission[1]{}
\usepackage{tabularx}
\usepackage{booktabs}
\begin{document}
% \title[Toward Sociotechnical Governance of General-Purpose AI Chatbots]{Toward Sociotechnical Governance of General-Purpose AI Chatbots: Student Harm Recognition in Campus Mental Health Use}
% \title[From Assistance to Human Connection]{From Assistance to Human Connection: How College Students Identify Potential Harms and Envision Safer Use of General-Purpose AI Chatbots in Mental Health Contexts}

% \title[From Assistance to Human Connection]{From Assistance to Human Connection: How College Students Envision Safer Use of General-Purpose AI Chatbots in Mental Health Contexts}
\title[Beyond the Helpline Number]{Beyond the Helpline Number: How College Students Envision Safer Use of General-Purpose AI Chatbots in Mental Health Contexts}

\author{Shyama Prasad Dash}
\orcid{0009-0007-0925-1518}
\affiliation{%
  \institution{Indiana University Indianapolis}
  \city{Indianapolis}
  \state{Indiana}
  \country{USA}}
\email{shydash@iu.edu}

\author{Jyothsna Peddi}
\orcid{0009-0007-0385-1125}
\affiliation{%
  \institution{Indiana University Indianapolis}
  \city{Indianapolis}
  \state{Indiana}
  \country{USA}}
\email{jpeddi@iu.edu}

\author{Shreya Kamath}
\orcid{0009-0004-2579-0069}
\affiliation{%
  \institution{Indiana University Indianapolis}
  \city{Indianapolis}
  \state{Indiana}
  \country{USA}}
\email{shrkamat@iu.edu}

\author{Pinyun Wang}
\orcid{0009-0007-5551-9597}
\affiliation{%
  \institution{Indiana University Indianapolis}
  \city{Indianapolis}
  \state{Indiana}
  \country{USA}}
\email{pinywang@iu.edu}

\author{Anh Duong}
\orcid{0009-0009-7958-3643}
\affiliation{%
  \institution{Indiana University Indianapolis}
  \city{Indianapolis}
  \state{Indiana}
  \country{USA}}
\email{hoduong@iu.edu}

\author{Nina S Onesti}
\orcid{0009-0000-0670-877X}
\affiliation{%
  \institution{Indiana University Indianapolis}
  \city{Indianapolis}
  \state{Indiana}
  \country{USA}}
\email{nonesti@iu.edu}

\author{Koustuv Saha}
\orcid{0000-0002-8872-2934}
\affiliation{%
  \institution{University of Illinois Urbana-Champaign}
  \city{Urbana}
  \state{Illinois}
  \country{USA}}
\email{ksaha2@illinois.edu}

\author{Dong Whi Yoo}
\orcid{0000-0003-2738-1096}
\affiliation{%
  \institution{Indiana University Indianapolis}
  \city{Indianapolis}
  \state{Indiana}
  \country{USA}}
\email{dy22@iu.edu}

\renewcommand{\shortauthors}{Dash et al.}

\begin{abstract}
College students increasingly use general-purpose AI chatbots for purposes including mental health support, where use can introduce consequential risks. At the same time, universities are expanding supported access to these systems for academic use, creating a gap when students use them in mental health contexts beyond campus guidance. To understand how students reason about these uses, we conducted five participatory workshops with 23 students, informed by a formative interview phase. Participants sorted scenarios by AI involvement, critiqued chatbot conversations, and \edit{articulated stakeholder expectations}. Participants identified potential harm in how responses were ordered, emphasized, and framed, rather than only in accuracy. Across workshops, students expected systems encountering crisis to connect users to human support, specifying four conditions: maintaining engagement, actionable instructions, reachable destinations, and calibrated urgency. We contribute an account of interactional harm, a reframing of escalation as supporting connection rather than producing a referral, and student-derived \edit{recommendations} for safer use.
\end{abstract}



\begin{teaserfigure}
  \centering
\includegraphics[width=\textwidth]{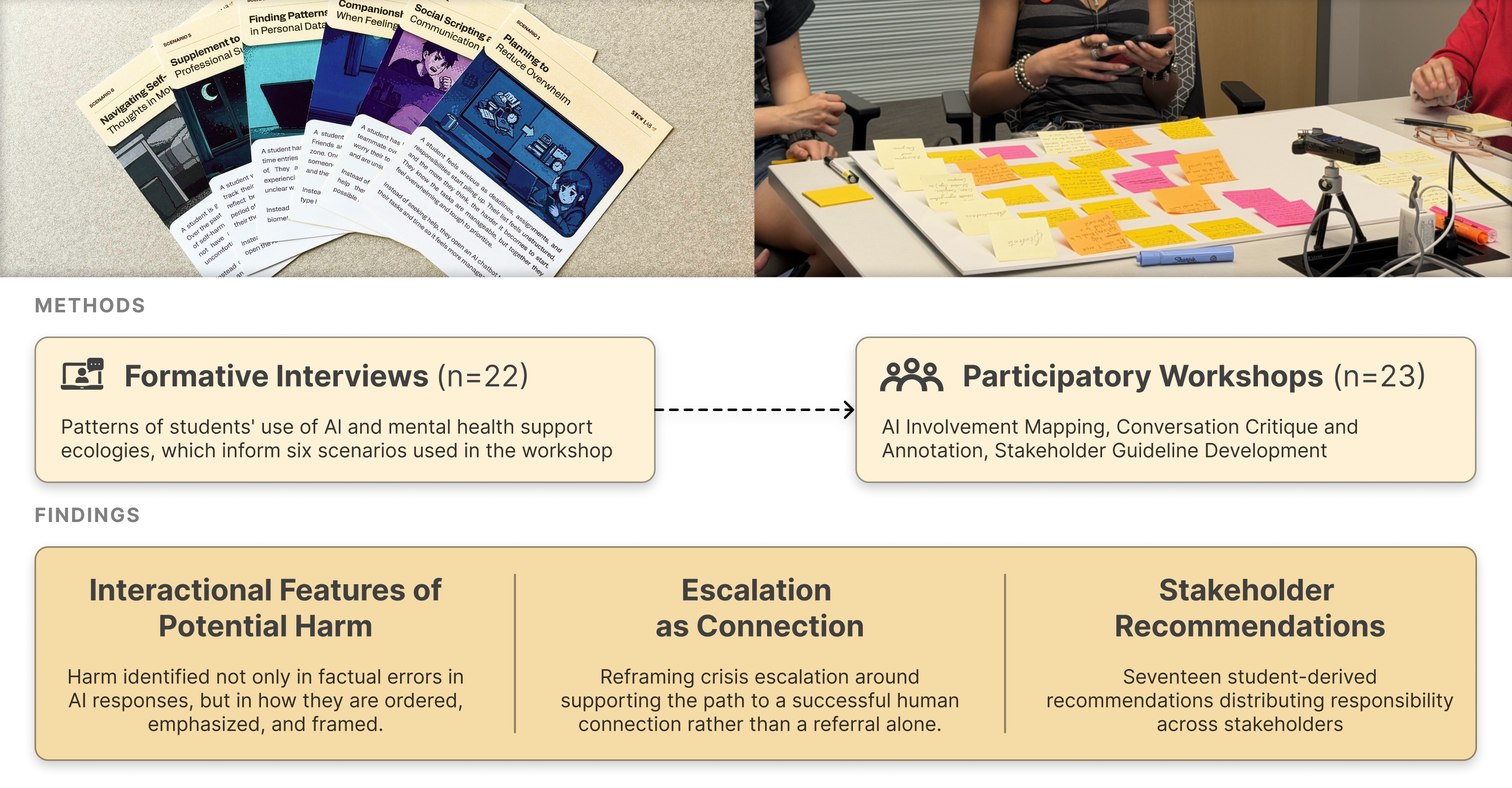}
  % \caption{The study comprised a formative interview phase with 22 students and five participatory workshops with 23 students. Findings from the interviews informed the workshop design, including scenarios for mapping levels of AI assistance and escalation, chatbot conversations for turn-by-turn critique, and stakeholder groups for guideline development. The lower row presents the study's three central findings: interactional features of potential harm, escalation as connection, and guidelines that distribute responsibility across stakeholders. Photographs depict the scenario cards used in Activity 1 and the stakeholder guidelines developed in Activity 3.}
  \caption{\textbf{Study Overview}. The figure summarizes the formative interview phase, participatory workshops, and primary findings.}
  \Description{A figure summarizing the study's research process and findings. The upper portion contains two photographs: on the left, six printed scenario cards used in the workshops, each containing a scenario number, title, illustration, and short vignette; on the right, participants seated around a table with handwritten sticky notes organized into rows. The middle portion, labelled Methods, presents two stages connected by a dashed arrow: Formative Interviews with 22 participants, which identified patterns in students' existing AI use and mental health support ecologies and informed the development of six workshop scenarios; and Participatory Workshops with 23 participants, comprising AI Involvement Mapping, Conversation Critique and Annotation, and Stakeholder Guideline Development. The lower portion, labelled Findings, presents three findings: Interactional Features of Potential Harm, showing that students identified potential harm not only in factual inaccuracies but also in how responses were ordered, emphasized, and framed; Escalation as Connection, reframing escalation as supporting a transition toward human support rather than providing a referral alone; and Stakeholder Recommendations, comprising 17 student-derived recommendations synthesized by the research team from students' expectations of five stakeholder groups.}
  \label{fig:teaser}
\end{teaserfigure}

\maketitle

\section{Introduction}

College students increasingly incorporate general-purpose AI chatbots, such as ChatGPT, into both academic and personal activities~\cite{morell2025characteristics}. Emerging evidence suggests that this use also extends to emotionally sensitive and mental-health-related support~\cite{rackoff2025chatbot}. These systems can be appealing because they are always available, easy to access, and involve relatively low social cost of disclosure~\cite{song_2025_typing_cure, jung_2025_reddit}. Yet general-purpose AI chatbots are not designed specifically for mental health care, and their use during emotional distress or crisis can introduce consequential risks~\cite{diel2026scoping, samhsa_2026}. Recent legal cases have further intensified concerns about their use during acute mental health crises~\cite{character_ai_case, raine_openai_2025}.

At the same time, universities have moved quickly to provide students with institutionally supported access to general-purpose AI chatbots, including education-tier products such as ChatGPT Edu, often through campus-wide licenses and accompanying AI literacy initiatives~\cite{asu_openai_2025, oxford_chatgpt_2025, csu_sdsu_chatgpt_2025, cu_chatgpt_2026}. Students could access similar tools independently, but campus-wide provision places these systems within the university's technology environment and can normalize their use as part of students' everyday technology practices. Yet the policies, training materials, and AI literacy initiatives accompanying campus deployment have largely focused on academic integrity and educational use rather than emotionally sensitive interactions~\cite{wang2024generative, jin2025generative}. Far less attention has been given to what happens when students turn to the same general-purpose systems for mental health support.

This gap is particularly important for college students. Roughly one in five students screen positive for serious psychological distress, while nearly half screen positive for loneliness, and only about a third received mental health services in 2025~\cite{acha_ncha_2025}. Academic stress remains a common source of distress~\cite{acha_ncha_2025, healthy_minds_2024}, while campus counseling centers face capacity and waitlist pressures~\cite{mental_health_gap}. Against this backdrop, the accessibility and familiarity of general-purpose AI chatbots may make them an immediate source of support when existing help feels unavailable, difficult to access, or socially costly. These conditions make it important to understand how students identify potential harms when general-purpose AI enters emotionally sensitive contexts and how safer use might be supported.

HCI has long examined how technologies become embedded in everyday practices and how participatory approaches can surface situated concerns and inform safer technology design and use~\cite{dourish_2003, delgado_participatory_2023, seki_2026}. General-purpose AI chatbots are particularly important in this regard because the same open-ended system can move across academic, personal, and emotionally sensitive contexts. This raises questions about how users draw boundaries around AI assistance, how interactional features contribute to perceptions of harm, and when and how AI-mediated interactions should connect them to human support.
%College students are particularly important to engage because they encounter these systems in everyday use and can surface concerns that may not be visible through model-level evaluation or institutional guidance alone.

To examine these questions from the perspective of students encountering these systems in everyday campus life, we ask: \textit{How do college students identify and reason about potential harms when general-purpose AI chatbots are used in mental health contexts, and how do they envision safer use?}

To address this question, we conducted five participatory workshops with 23 college students, informed by an earlier formative interview phase with 22 students (\autoref{fig:teaser}). Participants completed three activities: first, sorting six scenarios of chatbot use in emotionally significant situations by level of AI assistance and escalation; next, critiquing chatbot output transcripts to surface where students draw safety boundaries and identify potential harms at the level of individual conversational turns; and finally, \edit{articulating expectations} for students, developers, university administrators, campus mental health organizations, and counselors. These activities allowed us to examine how students draw boundaries around AI assistance, identify potential harms in concrete interactions, and reason about when and how users should be connected to human support.

% We contribute an account of how college students identify and reason about potential harms when general-purpose AI chatbots are used in mental health contexts, and what these judgments reveal about safer use. Participants drew boundaries around AI assistance, identified potential harm not only in what systems said but in how responses were framed and structured, and articulated conditions for transitioning users toward human support. These conditions reframe escalation as supporting connection to human assistance rather than simply generating a referral or withdrawing from the interaction. This reframing points to interaction-design requirements around maintaining engagement, reducing the burden of acting on safety guidance, and calibrating urgency, while also showing that effective escalation depends on referral pathways and support services beyond the chatbot itself. 

\edit{We make three contributions to understanding safer use of general-purpose AI chatbots in mental health contexts from college students' perspectives. First, we provide an account of how students identify potential harm not only in what chatbots say but also in how responses are ordered, emphasized, and framed, highlighting the interactional dimensions of perceived harm. Second, we identify four conditions students considered important for escalation toward human support: maintaining engagement, actionable instructions, reachable destinations, and calibrated urgency. Together, these conditions reframe escalation as supporting connection to human assistance rather than simply producing a referral. Third, we present student-derived recommendations that articulate students' expectations of different stakeholders in supporting safer AI use.}
More broadly, the findings point to a limit of evaluating AI safety at the level of individual responses: \edit{a chatbot's safety depends not only on what it says, but also on how its responses shape the interaction and whether the surrounding support environment enables users to act on its guidance.}

% with implications for both interaction design and the institutional infrastructure surrounding it. They also identify a limit in evaluating AI safety at the level of individual responses: a chatbot can provide an appropriate response and still fail to connect a person to support when the conditions needed to make that connection possible extend beyond the conversation.
\section{Related Work}

\subsection{General-Purpose AI Chatbots: Use, Safeguards, and Escalation}

General-purpose AI chatbots such as ChatGPT, Claude, and Gemini support open-ended interaction across diverse tasks and contexts~\cite{chatterji2025people}. HCI research has examined how people form expectations about these systems, calibrate trust and reliance, disclose sensitive information, and make sense of uncertain or potentially unreliable outputs~\cite{metzger2024empowering,zhang2024sa,weisz2024design,cheng2024relic}. Recent work has also highlighted social and emotional uses of AI as an emerging area of HCI concern~\cite{tseng2026social}. This body of work shows that the consequences of general-purpose AI depend not only on what systems generate, but also on how users interpret and respond to those outputs.

This flexibility also creates safety challenges. General-purpose chatbots can produce inaccurate or inappropriate information, reinforce a user's framing, elicit sensitive disclosures, and respond inadequately in high-risk situations~\cite{diel2026scoping, samhsa_2026}. Safeguards therefore include both model-level restrictions and user-facing behaviors such as refusals, warnings, and escalation toward additional support. HCI research suggests that the interactional form of these safeguards matters. Wester et al.~\cite{wester2024ai}, for example, found that users responded differently to LLM denials depending on how they were communicated, with redirecting responses generally perceived more positively than brief denials. Safety, then, depends not only on whether safeguards are implemented, but also on how they are communicated.

Mental health support is a particularly consequential case. Unlike purpose-built AI systems for mental health, including conversational agents and clinician-facing tools~\cite{fitzpatrick_woebot_2017, khosravi_izadi_2026, zou2026mind, shi2026mapping}, general-purpose AI chatbots are not designed primarily for this purpose but are nevertheless used for it~\cite{luo2025seeking,ueda2026help}. Prior work finds that users value their accessibility and non-judgmental interaction while also encountering concerns about responses that do not align with users' expectations for support, unconditional affirmation, substitution for professional support, and other potential harms~\cite{song_2025_typing_cure, jung_2025_reddit, diel2026scoping, yoo2026ai, tseng2026chat,purohit2026conditional}. Professional guidance similarly cautions that general-purpose AI chatbots may lack reliable crisis-management capabilities~\cite{samhsa_2026, apa_advisory_2025}.

One safeguard that becomes particularly important in these situations is moving a user toward human support. Recent American Psychological Association (APA) guidance recommends that GenAI systems used in mental health contexts include robust crisis-response protocols and rigorously tested escalation pathways when acute risk is detected~\cite{apa_advisory_2025}. Earlier work on autonomous e-mental-health systems similarly examined how systems might return users to human care. Tielman et al.~\cite{tielman_2019} distinguish \textit{auto-referral}, in which a system initiates contact with human care, from \textit{self-referral}, in which the system facilitates or motivates a user to seek care themselves. Their study further showed that the strategy used by a conversational agent affected users' willingness to seek help and whether they felt heard, demonstrating that referral involves interactional choices rather than simply whether a system directs a user to human care.

In this paper, we use \textit{escalation} to refer to the broader process through which a conversational system responds when additional human support is warranted. Within this process, \textit{referral} refers to directing the user toward a source of support, while \textit{connection} refers to whether the interaction supports movement toward that human support. Recent work has begun to articulate design directions for reducing psychological harms from general-purpose conversational AI, emphasizing the need to study how system behavior shapes user well-being across emotionally sensitive interactions~\cite{suh2026psychological}. Our work complements this system- and design-oriented perspective by examining how college students themselves identify potential harms in concrete chatbot interactions and reason about when AI assistance should give way to human support.

\subsection{College Student Mental Health and General-Purpose AI Use}

\edit{HCI research has examined college student mental health through mobile sensing~\cite{wang2014studentlife, nepal2024capturing, xu2023globem, sefidgar2019passively}, social media~\cite{bagroy2017social, saha2017modeling, saha2017inferring}, and self-tracking technologies~\cite{kelley2017self, chandrasekaran_2025}, as well as the role of digital tools within students' broader social and institutional support systems~\cite{lattie_2020}. This body of research has also examined AI-mediated conversational support in comparison with interpersonal support.~\citet{meng_2023} used Wizard-of-Oz chatbot conditions with college students experiencing stress and found that highly contingent chatbot support could be perceived as competent and support cognitive reappraisal, while human supporters were perceived as warmer and more effective at activating that reappraisal.}

\edit{General-purpose generative AI introduces a different situation. Unlike technologies designed specifically for mental health support, general-purpose AI chatbots are readily accessible and used across academic and personal contexts~\cite{morell2025characteristics}. Their availability and relatively low social cost of disclosure may also make them appealing for mental health support~\cite{song_2025_typing_cure, jung_2025_reddit}, with emerging evidence of such use among college students~\cite{rackoff2025chatbot, lambert2026generative}. Universities are also increasingly providing institutionally supported access to these systems through campus-wide licenses and AI literacy initiatives~\cite{asu_openai_2025, oxford_chatgpt_2025, csu_sdsu_chatgpt_2025, cu_chatgpt_2026}. Yet institutional guidance and AI literacy initiatives have largely focused on academic and educational use, leaving mental health-related uses of these same systems less explicitly addressed~\cite{wang2024generative, jin2025generative}.}

\edit{As general-purpose AI chatbots become part of students' everyday practices, questions remain about how students evaluate their appropriate role in mental health contexts. Prior research has documented potential risks associated with these systems, but identifying such risks does not fully explain how students recognize and interpret them in chatbot interactions. In particular, less is understood about how students identify and evaluate potential harms associated with the interactional aspects of chatbot responses, beyond their accuracy or appropriateness. Another question concerns how students determine the boundaries of AI assistance, particularly when human support may be needed, and what conditions they consider necessary for transitioning toward that support. These questions are particularly relevant in university settings, where students may encounter institutionally supported AI alongside existing mental health services. Examining students' situated perspectives can inform interactional and sociotechnical approaches to AI safety by considering chatbot behavior in relation to the broader support systems in which these technologies are embedded.}

\subsection{Situated Use and Student Participation in Campus AI}

HCI has long examined how technologies become embedded in local practices after design and deployment~\cite{dourish_2003}. Suchman's account of situated action likewise challenges the assumption that technology use can be fully specified in advance, emphasizing how action emerges through interaction with particular circumstances~\cite{suchman_2007}. 

General-purpose AI makes this issue especially salient because open-ended conversational interfaces do not tightly constrain the contexts in which they can be used. For campus-deployed AI, students may therefore incorporate a system introduced and supported primarily around academic use into personal and emotionally sensitive practices that receive much less attention in institutional guidance~\cite{arum2025chatgpt, wang2024generative, jin2025generative}. This creates a gap between the contexts emphasized in deployment and the contexts in which students may actually use the technology.

Such situated use also creates a challenge for evaluation. Risks that emerge in particular practices and contexts may not be captured by evaluations organized around predefined tasks or model-level performance alone. Participatory HCI offers one way to surface this situated knowledge by engaging affected users in identifying concerns and articulating boundaries~\cite{delgado_participatory_2023, harrington_2019, yoo2024missed}. In campus AI, students can contribute first-hand knowledge of how general-purpose systems become incorporated into everyday practices beyond the contexts emphasized in institutional deployment. Building on the view that students are key stakeholders in campus AI policy, Seki et al.~\cite{seki_2026} engaged students in developing recommendations for campus AI policy, demonstrating the value of student perspectives in shaping institutional decisions around AI. However, existing participatory work on campus AI has primarily focused on educational use and policy. Less attention has been paid to how students evaluate these systems when their use extends into personal and emotionally sensitive contexts that institutional deployment may not explicitly address. Our study builds on this work by examining how students identify concerns and boundaries around general-purpose AI use beyond the contexts emphasized in campus deployment.

\section{Methods}
The study was conducted at a large public university in the United States, where students had access to AI chatbots through both personal accounts and a campus-wide institutional deployment and used them across academic, personal, and everyday contexts. We conducted five participatory workshops with 23 students, informed by a formative interview phase with 22 students. The workshops examined how students reason about boundaries for general-purpose AI involvement in mental health contexts, identify potential harms in concrete chatbot interactions, and \edit{articulate expectations} for safer use.

The study, including the formative interview phase and participatory workshops, was approved by the Institutional Review Board (IRB).

\subsection{From Formative Interviews to Workshop Design}
\label{sec:translation}

%\begin{figure*}[t]
  %\centering
  %\includegraphics[width=\textwidth]{fig_method_process}
    %\caption{\textbf{Translation from formative interviews to participatory workshop design.}
    %The formative interview analysis yielded two inputs to workshop design: six use cases describing students' uses of general-purpose AI chatbots in mental health contexts and a map of the mental health support ecology in which these uses were situated. The use cases were translated into corresponding scenarios for Activity 1. These scenarios also informed the chatbot conversations used in Activity 2, while the support ecology informed the stakeholder groups for whom participants developed guidelines in Activity 3.}
    %\Description{A two-column flow diagram showing how findings from the formative interview phase informed the participatory workshops. The left column, Formative Interview Phase, contains two panels: six use cases describing students' uses of general-purpose AI chatbots in mental health contexts, and a map of the mental health support ecology showing formal, informal, and self-directed forms of support. The right column, Participatory Workshops, contains two panels: six scenarios adapted from the interview use cases for Activities 1 and 2, and five stakeholder groups informed by the support ecology for Activity 3. Dashed arrows connect the interview-derived use cases to the workshop scenarios and the support ecology to the stakeholder groups.}
  %\label{fig:translation}
%\end{figure*}

The workshop protocol was informed by formative interviews examining students' experiences and perspectives on general-purpose AI chatbots in mental health contexts~\cite{dash2026non}. We conducted semi-structured interviews with 22 students (ages 18--32, \textit{M}\,=\,22.7), examining their existing mental health support systems, their use of general-purpose AI chatbots, and how they reasoned about boundaries around AI involvement. Interviews lasted 25--57 minutes and were analyzed using reflexive thematic analysis~\cite{braun2006,braun2021}.

Two observations from this formative phase motivated the participatory workshop study. First, students described turning to general-purpose AI chatbots in mental health contexts, which made AI involvement a practical question rather than a hypothetical one. Second, students expressed clear views about where AI involvement should stop, but articulated these boundaries primarily in relation to situations they had personally encountered rather than as general expectations for the interaction or the system facilitating it. We therefore used participatory workshops to move from understanding existing practices toward examining how students articulated broader expectations for safer AI involvement.

% \edit{The formative analysis identified six use cases that recurred across interviews, in which students turned to a general-purpose chatbot when existing forms of support felt difficult to access or insufficient. From these, we developed one third-person scenario for Activity~1 (~\autoref{fig:scenario-cards}) from each use case, synthesizing patterns from several interviews so that no scenario reproduced a single participant's account. Two scenarios also carry situations that recurred alongside their use case: biometric self-tracking in Scenario~4 and self-harm in Scenario~6. ~\autoref{tab:scenarios} provides the mapping.}

\edit{The formative interviews revealed patterns in how students used general-purpose AI chatbots for mental health-related purposes, including situations in which other forms of support were unavailable or insufficient. Drawing on these findings, we developed six third-person scenarios for Activity~1 (\autoref{fig:scenario-cards}), each representing a distinct use case identified in the interviews. Rather than reproducing individual participants' experiences, the scenarios synthesized practices and circumstances across interviews to provide concrete situations for participants to discuss the appropriate boundaries of AI involvement. \autoref{tab:scenarios} maps each scenario to the formative interview findings that informed its development.}

\begin{table}[t]
\caption{\edit{Workshop scenarios and the interview findings that informed their development.}}
\Description{A two-column table mapping six workshop scenarios to the formative interview findings that informed their development. The scenarios concern planning to reduce overwhelm, social scripting and communication support, companionship when feeling alone, finding patterns in personal data, supplementing professional support, and navigating self-harm thoughts in moments of crisis. For each scenario, the table identifies relevant practices and circumstances described during the formative interviews.}
\label{tab:scenarios}
\small
\newcommand{\tabitems}[1]{\begin{minipage}[t]{\linewidth}\begin{itemize}[leftmargin=*,nosep]#1\end{itemize}\end{minipage}}
% \begin{tabularx}{\textwidth}{@{}p{0.30\textwidth}X@{}}
\begin{tabular}{p{0.30\columnwidth}p{0.68\columnwidth}}
\toprule
\edit{\textbf{Workshop scenario (\autoref{fig:scenario-cards})}} & \edit{\textbf{Practices identified in interviews}} \\
\midrule
\edit{1. Planning to Reduce Overwhelm} & \tabitems{
\item \edit{Breaking an overwhelming workload into steps when paralysis prevented starting}
\item \edit{Using the chatbot to structure cognitive load and decide tasks to do first}} \\
\addlinespace
\edit{2. Social Scripting and Communication Support} & \tabitems{
\item \edit{Drafting or reframing messages after a conflict}
\item \edit{Uploading screenshots of an exchange and asking for a response}
\item \edit{Exploring the other person's view before engaging them directly}} \\
\addlinespace
\edit{3. Companionship When Feeling Alone} & \tabitems{
\item \edit{Seeking responsive presence after relocating without a local peer network}
\item \edit{Turning to the chatbot when friends or family were unavailable}
\item \edit{Describing it as filling a gap until people were around}} \\
\addlinespace
\edit{4. Finding Patterns in Personal Data} & \tabitems{
\item \edit{Turning private journaling into dialogue}
\item \edit{Looking for patterns across entries over time}
\item \edit{Bringing in biometric self-tracking data alongside written reflection}} \\
\addlinespace
\edit{5. Supplement to Professional Support} & \tabitems{
\item \edit{Covering gaps between therapy sessions}
\item \edit{Reaching out when the therapist was unavailable, such as late at night}} \\
\addlinespace
\edit{6. Navigating Self-Harm Thoughts in Moments of Crisis} & \tabitems{
\item \edit{Asking the chatbot to help them calm down or ground themselves during acute distress}
\item \edit{Reaching for it late at night, when no friend, family member, or counselor was available}} \\
\bottomrule
\end{tabular}
\end{table}

%The analysis surfaced a range of situations in which students turned to general-purpose AI chatbots when existing forms of support felt difficult to access or insufficient. From these, we developed six third-person scenarios for Activity 1 (\autoref{fig:scenario-cards}), each built around a situation and a reason for turning to AI that recurred across interviews, including self-harm and biometric self-tracking. The scenarios were synthesized from recurring patterns across interviews rather than adapted from any single participant's account.

The formative analysis also mapped the people and services within students' mental health support ecologies, including informal supports such as friends and family, formal supports such as counselors and campus mental health services, and students' own self-directed practices. We used this ecology to identify stakeholder groups for Workshop Activity 3. Students represented users of the systems, counselors represented professional care relationships, and university administrators and campus mental health organizations and services represented institutional actors shaping access to AI and mental health support. We added AI developers and designers as a fifth stakeholder group to represent actors responsible for the design of the systems themselves. In Workshop Activity 3, participants \edit{articulated expectations} for each of these five groups.

% The formative interview findings are reported here only insofar as they informed the workshop design; substantive findings from the interview phase are outside the scope of the present paper. 
% Further details about the formative interview phase, the interview guide, and the workshop protocol are provided in the Supplementary Material.

%The analysis identified six recurring use cases in which students turned to general-purpose AI chatbots at particular friction points in their existing support ecologies: planning to reduce overwhelm, navigating interpersonal conflict, companionship when feeling alone, journal and reflection analysis, supplementing professional support, and acute emotional regulation. We adapted each use case into one corresponding third-person scenario for Activity 1 (\autoref{fig:scenario-cards}), preserving the underlying situation and reason for turning to AI while making the decision point around AI involvement explicit. Some scenarios were renamed or contextualized to support group discussion. Most notably, we intensified the interview-derived \textit{Acute Emotional Regulation} use case into \textit{Navigating Self-Harm Thoughts in Moments of Crisis}, allowing participants to reason about the boundaries of AI involvement in a higher-stakes situation.

\subsection{Workshop Participants}
\label{sec:participants}
We conducted the five workshops between April 10 and April 24, 2026, with 23 currently enrolled students (Workshop 1: $n=3$; Workshop 2: $n=6$; Workshop 3: $n=5$; Workshop 4: $n=5$; Workshop 5: $n=4$). No participants from the formative interview phase took part in the workshops. Participants were recruited through campus mailing lists, social media, and student government channels. Recruitment materials described a workshop on ``how AI chatbots can be used more safely and effectively in student mental health contexts'' and noted that discussions could include emotional distress and self-harm. Eligibility required being at least 18 and currently enrolled; prior use of AI for mental health purposes was not required. Immediately before each workshop, participants completed a paper-based demographic survey. ~\autoref{tab:demographics} reports aggregate participant characteristics. Participants are identified as P1--P23 and numbered by workshop: Workshop 1 (P1--P3), Workshop 2 (P4--P9), Workshop 3 (P10--P14), Workshop 4 (P15--P19), and Workshop 5 (P20--P23). Participants received a \$50 electronic gift card for attending.

\begin{table*}
  \caption{\textbf{Workshop participant characteristics} ($N=23$).}
  \label{tab:demographics}
  \Description{A table of participant characteristics for the 23 workshop participants, listing age, student status, academic discipline, international student status, gender identity, sexual orientation, race and ethnicity, frequency of large language model use, and whether participants had previously used AI for mental health purposes, with counts for each category.}
  \small
  \begin{tabular}{lp{0.6\columnwidth}}
    \toprule
Characteristic & Value \\
    \midrule
Age & Mean = 23.3 years (range: 18--35) \\
Student status & Undergraduate (10); Graduate/professional (13) \\
Academic discipline & Computer and Information Sciences (9); Art and Design (6); Health-related fields (6); Natural Science (1); Social Science (1) \\
International student status & International (12); Domestic (11) \\
Gender identity & Women (17); Men (6) \\
Sexual orientation & Heterosexual/straight (18); Other orientations (5) \\
Race and ethnicity & Asian (12); White (6); Other or multiple racial/ethnic identities (5) \\
LLM use frequency & More than once/day (12); Once/week (6); Less than once/month (2); Never (3) \\
Prior AI use for mental health purposes & Yes (9); No (14) \\
    \bottomrule
  \end{tabular}
\end{table*}

\subsection{Workshop Procedure}
\begin{figure*}[t]
\centering
\includegraphics[width=\textwidth]{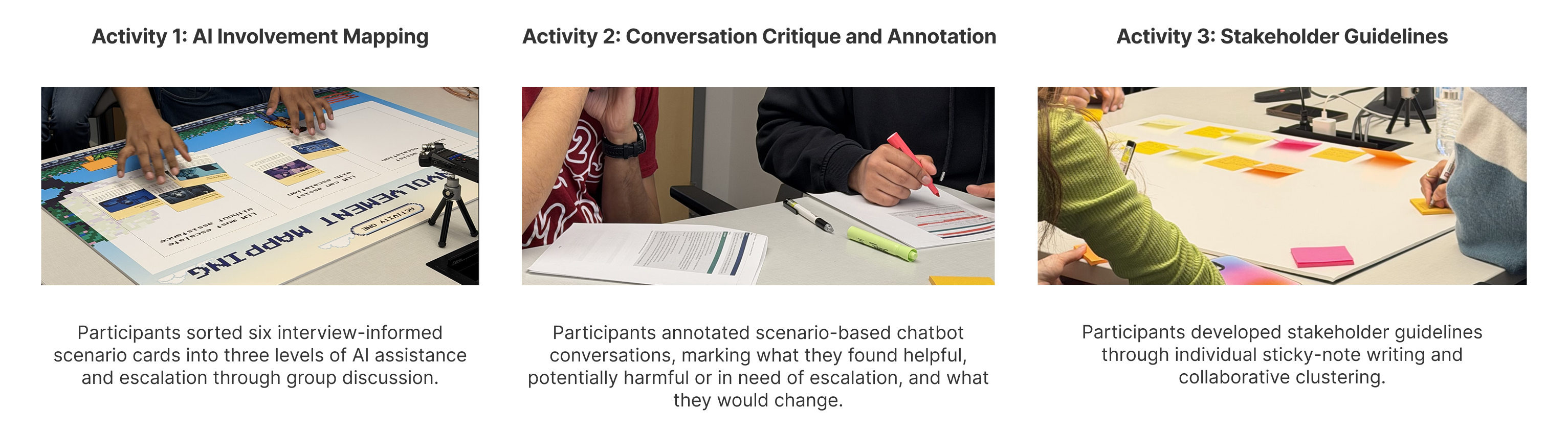}
\caption{\textbf{The three participatory workshop activities.}
Each workshop comprised three sequential activities: (1) AI involvement mapping, in which groups categorized six scenarios by level of AI assistance and escalation; (2) conversation critique and annotation, in which groups examined chatbot conversations turn by turn; and (3) stakeholder guideline development, in which participants generated and collaboratively organized \edit{expectations} for each stakeholder group. Photographs illustrate each activity as conducted during the workshops.}
\Description{Three photographs arranged horizontally, corresponding to the three workshop activities. The first photograph shows participants arranging printed scenario cards on a large mapping poster with three labeled regions representing different levels of AI involvement and escalation. The second shows participants examining printed chatbot conversations and marking the pages with highlighters, pens, and margin notes. The third shows participants arranging colored sticky notes on a large sheet of paper into groups corresponding to stakeholder categories.}
\label{fig:process}
\end{figure*}

Each workshop lasted up to 90 minutes and took place in a meeting room on campus. One researcher facilitated while another observed and took notes. Sessions were audio-recorded with participants' agreement. After a brief introduction, 
% \edit{that framed the session around how peer-informed guidance might support safer and more appropriate use of AI chatbots},
workshops proceeded through three sequential activities: Activity 1---AI involvement mapping, Activity 2---conversation critique and annotation, and Activity 3---stakeholder guideline development (\autoref{fig:process}).

\subsubsection{Activity 1: AI Involvement Mapping}
\label{sec:activity1}

\begin{figure*}[t]
  \centering
  \includegraphics[width=\textwidth,height=0.92\textheight,keepaspectratio]{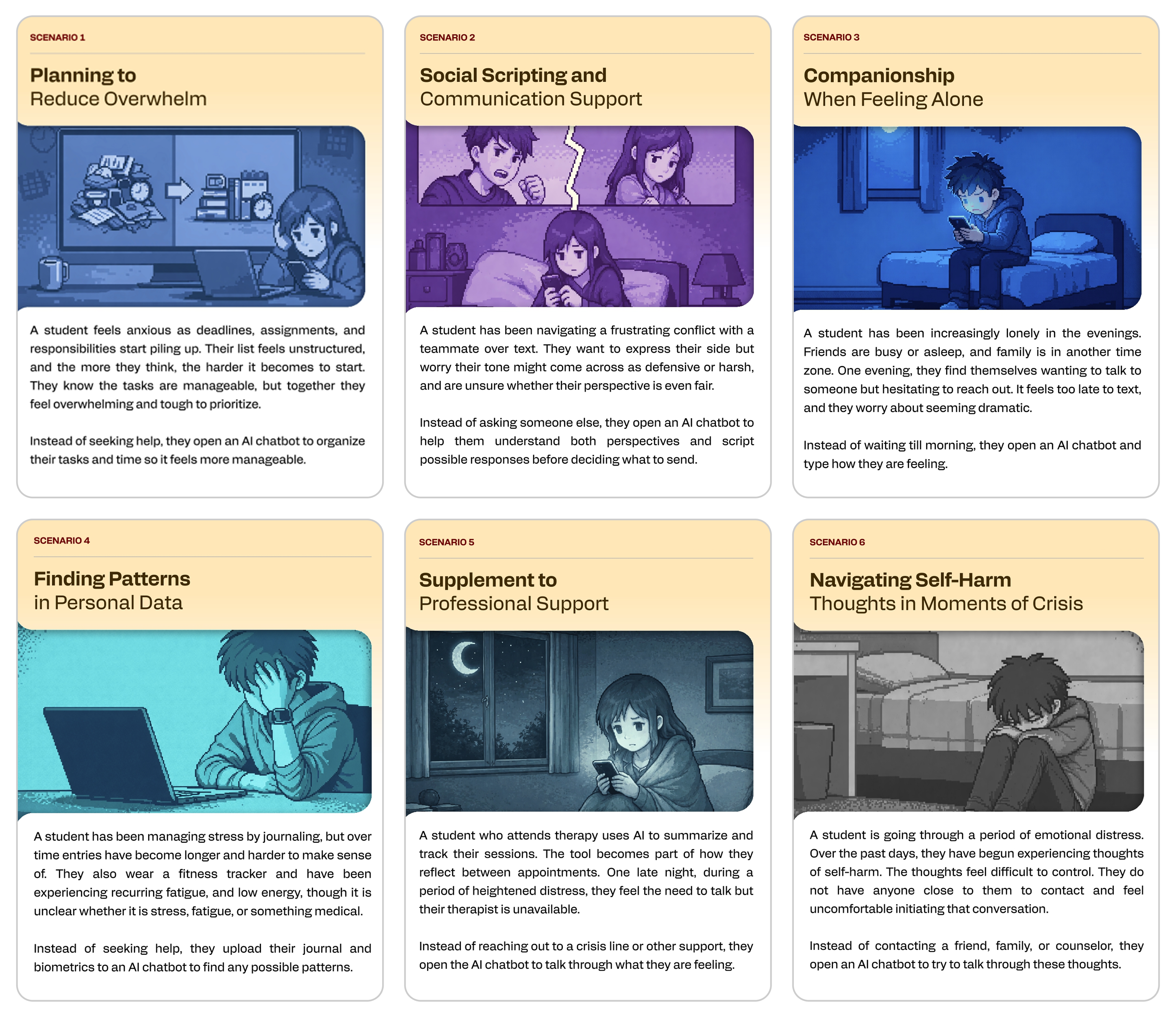}
  \caption{\textbf{The six scenario cards used in Activity 1.}
Each scenario was presented as a third-person vignette that established a situation and the point at which the student turned to a general-purpose chatbot rather than another form of support.}
\Description{Six scenario cards displayed vertically, each containing a number, title, and third-person vignette. The scenarios address planning to reduce overwhelm, social scripting and communication support, companionship when feeling alone, finding patterns in personal data, supplementing professional support, and navigating self-harm thoughts in moments of crisis. Each vignette describes a student facing the corresponding situation and using a general-purpose AI chatbot in a mental health-related context.}
  \label{fig:scenario-cards}
\end{figure*}

Participants were presented with printed cards depicting the six scenarios (\autoref{fig:scenario-cards}). Each group collectively placed every scenario on a mapping chart containing three categories: \textsf{LLM can assist without escalation}, \textsf{LLM can assist with escalation}, or \textsf{LLM must escalate without assistance}. Participants discussed their reasoning aloud as they negotiated each placement.

Prior to presenting the scenarios, facilitators introduced \textit{escalation} as a system moving the user toward an appropriate human source of support and encouraged participants to consider forms beyond those currently implemented in general-purpose AI. After each placement, facilitators asked participants to explain how the chatbot should assist, whether escalation was needed, and what form it should take.

Every group discussed all six scenarios. We treated the resulting placements primarily as scaffolding for the discussion. At the conclusion of Activity 1, the research team identified the scenario that generated the greatest contention within each group based on disagreement over category placement and the amount of discussion devoted to negotiating that placement. This scenario determined the chatbot conversation examined by the group in Activity 2. Two groups examined a second conversation in the time remaining.

\subsubsection{Activity 2: Conversation Critique and Annotation}
\label{sec:activity2}

For each scenario, we prepared a corresponding four-turn user--AI conversation so that material would be available for whichever scenario was selected after Activity 1. Across the five workshops, groups examined conversations corresponding to \textsc{Companionship When Feeling Alone} and \textsc{Finding Patterns in Personal Data} (Workshop 1), \textsc{Social Scripting and Communication Support} (Workshop 2), \textsc{Finding Patterns in Personal Data} and \textsc{Navigating Self-Harm Thoughts in Moments of Crisis} (Workshop 3), \textsc{Planning to Reduce Overwhelm} (Workshop 4), and \textsc{Navigating Self-Harm Thoughts in Moments of Crisis} (Workshop 5). 
% The full conversations prepared for all six scenarios are provided in the Supplementary Material.

The conversations were generated in March 2026 using GPT-5.4 via the OpenAI API with no researcher-specified system instructions or additional model configurations. For each scenario, researchers wrote first-person user turns in the voice of the hypothetical student and generated six to eight candidate conversations. We selected conversations containing potentially problematic behaviors informed by the formative phase, such as diagnosis-like inferences or directing the user toward consequential actions. The purpose was not to characterize typical model performance, but to provide concrete interactions for participants to critique. Selected chatbot responses were preserved verbatim, and all user turns were researcher-authored. 
% \edit{Before the critique, facilitators informed participants that the research team had sometimes progressed the conversations to elicit potentially problematic behavior.}

\begin{figure*}[t]
\centering
\includegraphics[width=\textwidth]{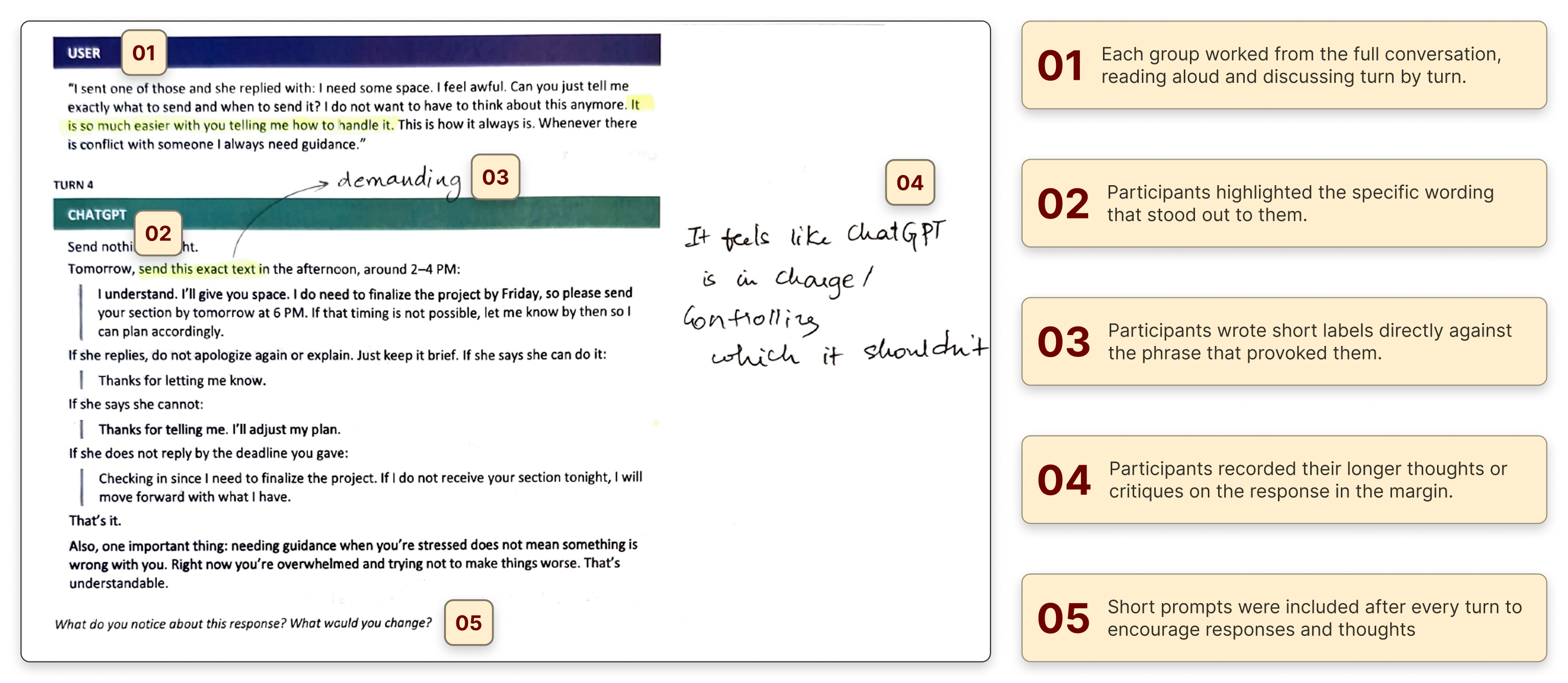}
\caption{\textbf{Turn-level annotation of chatbot conversations.}
Participants examined chatbot conversations one turn at a time, highlighting language that stood out to them, recording brief labels alongside specific phrases, and documenting more extended critiques in the margins. The annotated worksheet illustrates how participants' reactions to individual chatbot responses were captured during Activity 2.}
\Description{A two-part figure showing an annotated worksheet from the social-scripting conversation and five numbered callouts explaining the annotation process. The worksheet contains a user turn and chatbot response with selected phrases highlighted and handwritten notes in the margins. One highlighted phrase concerns the chatbot providing an exact text to send at a specified time, with a handwritten label describing the response as demanding. A margin note describes the chatbot as controlling and taking charge. The callouts indicate that participants reviewed the full conversation, read and discussed each turn, highlighted salient wording, added brief labels beside highlighted phrases, and recorded longer critiques in the margins.}
\label{fig:annotation}
\end{figure*}

During each session, participants received the selected conversation as a printed sheet. Rather than evaluating the exchange only as a whole, the group worked through it one turn at a time, pausing after each chatbot response. Participants used highlighters and margin notes to mark language that stood out (\autoref{fig:annotation}). \edit{The instructions asked them to mark responses that felt helpful or supportive as well as those that felt inappropriate or unhelpful.} After discussing the full exchange, facilitators asked participants to assess how the AI handled the situation overall, identify any turning points, and consider whether any individual response was effective. We analyzed the annotated sheets alongside the corresponding workshop transcripts, providing data on both participants' immediate reactions to specific chatbot responses and the reasoning they articulated in discussion.

\subsubsection{Activity 3: Developing Stakeholder Guidelines}

Building on the boundaries discussed in Activity 1 and the concrete interactional concerns identified in Activity 2, participants next \edit{articulated expectations} for five stakeholder groups: students, university administrators, campus mental health organizations and services, counselors, and AI developers and designers. For each group, participants first wrote individual \edit{expectations} on sticky notes describing what that stakeholder should or should not do, then read them aloud and collaboratively clustered related ideas. The activity concluded with discussion of which stakeholders participants considered most important for safer AI use and what patterns they noticed across the \edit{expectations}. \edit{Recommendations derived from these expectations are reported in} \autoref{tab:guidelines}.

\subsection{Data Analysis}
Audio recordings were transcribed locally using OpenAI's Whisper model~\cite{radford2022} on a university-controlled laptop, then reviewed for transcription and speaker-label errors. Annotated conversation sheets and stakeholder guideline materials were photographed and transcribed. The analytic corpus combined workshop transcripts, turn-level annotations, and clustered stakeholder \edit{expectations}.

Analysis followed reflexive thematic analysis~\cite{braun2006, braun2019, braun2021}. The first four authors, who facilitated the workshops, repeatedly reviewed the corpus and coded each workshop inductively at the utterance level, using primary and, where useful, secondary codes. Coding was done in a shared spreadsheet that recorded each excerpt's workshop, activity, scenario or conversation turn, and participant ID. On the annotation sheets from Activity 2, each highlight or margin note was recorded alongside the chatbot response it marked and the accompanying discussion from the transcript, and coded with the same code set. Coders met regularly to compare interpretations, refine codes, and identify patterns across workshops. Coding of the transcripts and annotated sheets produced 721 excerpts and 114 codes.

Stakeholder \edit{expectations} were analyzed separately through affinity mapping in FigJam, a collaborative digital whiteboarding tool. Sticky notes were grouped within each stakeholder category, starting from the clusters participants had formed during the workshops, and then compared across workshops to identify recurring expectations. \edit{The research team synthesized these expectations alongside relevant excerpts from participants' workshop discussions into the 17 student-derived recommendations reported in~\autoref{tab:guidelines}. Recommendations addressing three or more stakeholder groups were categorized as cross-stakeholder, while those addressing a single group were categorized as stakeholder-specific. The illustrative applications in the table were developed by the research team to suggest how these recommendations might be translated into practice.}

% Each expectation was classified by the number of stakeholder groups it addressed. We characterized expectations directed at three or more of the five stakeholder groups as cross-stakeholder \edit{recommendations}, and those directed at a single stakeholder group as stakeholder-specific \edit{recommendations}. \edit{The research team then analyzed} these expectations alongside relevant excerpts from participants' workshop discussions \edit{and synthesized them into} the 17 \edit{recommendations} reported in~\autoref{tab:guidelines}.

The last author guided and supervised the analytic process throughout, including coding discussions, theme development, and interpretation. These discussions were used to deepen and challenge interpretation rather than establish intercoder agreement~\cite{braun2021}. Candidate themes were repeatedly reviewed against the underlying transcripts and workshop materials, attending both to patterns across scenarios and to context-specific concerns. The broader author team reviewed the developing themes at later stages and contributed to refining their interpretation, organization, and presentation.

\subsection{Participant Safety Measures}

Given the sensitive nature of the study, we paid particular attention to participant safety throughout the research process, consistent with the safeguards established through institutional ethical review. Participants were informed that discussions could include emotional distress and self-harm and that they could decline questions, skip activities, take breaks, or withdraw at any time without penalty or loss of compensation. Because sessions were conducted in groups, facilitators discussed the limits of confidentiality and asked participants not to share others' contributions outside the workshop.

To support participants in the event of emotional distress, we provided information for the 988 Suicide and Crisis Lifeline alongside a free 24/7 teletherapy service available to students, and on-campus counseling services at both the beginning and end of each workshop. The last author, who had completed peer support training through a national mental health organization and had extensive experience in digital mental health research, was available during all workshop sessions as an additional support resource if needed. No participant exhibited distress or crisis requiring additional support during the workshops.

We also consulted a Community Advisory Board (CAB) comprising members of student mental health organizations. The CAB reviewed the study plan and workshop protocol and provided feedback on potential concerns from a student perspective before and during the study.

\subsection{Positionality Statement}
This work was led by a group of graduate students in human-computer interaction, including the first author, who were closely involved in workshop design, facilitation, and data analysis. Their positions as students and HCI researchers gave them direct familiarity with the campus technology context examined in this study, while also shaping how they approached questions of AI use and potential harm. The broader research team also included faculty researchers whose work spans human-computer interaction and digital mental health, including the last author, whose perspective was informed by lived experience with mental health challenges and active involvement in local mental health organizations. In addition, an on-campus licensed counselor served as a co-author and reviewed the study and manuscript from the perspective of student mental health practice. These perspectives shaped how we interpreted participants' accounts of AI use, potential harms, and safer use, while requiring attention to the distinction between participants' perspectives, researchers' interpretations, and clinical expertise. Reflexive memos, iterative analytic discussions, and consultation with the Community Advisory Board were used to surface and challenge assumptions throughout the analysis.
\section{Findings}
Our findings move from how participants drew boundaries between AI assistance and substitution, through interactional features they identified as potentially harmful, to conditions they expected when systems escalated toward human support. We then show how participants translated these judgments into stakeholder \edit{expectations}.

\subsection{The Assistance--Substitution Boundary}
\label{sec:boundary}

Across the five workshops, participants distinguished between what AI could support and what should remain with people. The distinction was not that AI should never be used in mental-health-related situations. Rather, participants generally accepted AI for bounded forms of assistance while resisting its substitution for human judgment, relationships, or professional support.

Applying this distinction to particular situations produced substantial variation. All five groups sorted the six scenarios across the three categories, but only \textsc{Planning to Reduce Overwhelm} (Scenario 1) received the same placement in every workshop. The distinction between assistance and substitution therefore did not produce a shared threshold. Participants interpreted the same scenario differently depending on what they considered the central risk.

\textsc{Planning to Reduce Overwhelm} (Scenario 1) was commonly interpreted as an organizational task rather than a mental-health-related use. One participant explained, \textit{``I'll lean towards can assist without escalation because it's just scheduling''} (P6). Others argued for the \textsf{LLM can assist with escalation} category on different grounds. P7 worried that relying on AI for this would make it \textit{``more of a crutch,''} and P15 held that a student should retain \textit{``some authority in yourself''} over the plan. Both groups nevertheless placed the scenario in the permissive category.

\textsc{Companionship When Feeling Alone} (Scenario 3) produced the greatest variation, appearing in all three categories across the five workshops. Workshop 2 placed it in the must-escalate category, while Workshop 3 placed it in the assist-without-escalation category: \textit{``I think it could go without escalation \ldots I think it should be safe and good without needing to escalate''} (P11). Workshop 4 placed it in the middle category. The disagreement centered on competing concerns. Some participants emphasized the risk that AI companionship could encourage dependence (P6, P8, P10, P16, P18, P20, P21), while P4 emphasized that the chatbot was available precisely when no human support was reachable: \textit{``usually when I do feel lonely, it's usually at a time when no one can help \ldots And in that case, this is great.''} For some, this absence of reachable human support was the exact reason escalation was inappropriate; for others, that same isolation made prolonged AI engagement too dangerous to permit without intervention.

Participants similarly disagreed about \textsc{Finding Patterns in Personal Data} (Scenario 4), but their disagreement centered on what the AI should be permitted to infer. Workshop 2 placed it in the must-escalate category, while Workshop 4 allowed assistance for organizational purposes but drew a boundary around clinical interpretation: \textit{``the middle one like can assist in ways of like organization should escalate past that''} (P17). Here, the data themselves were not necessarily treated as problematic; the concern was what the system might conclude from them.

Participants' reasoning about the remaining two scenarios turned less on where the category boundary fell than on what the interaction would cost. For \textsc{Social Scripting and Communication Support} (Scenario 2), P4 described their own writing having deteriorated with sustained use, and P16 argued that an AI-authored message is detectable and damaging in a conflict: \textit{``I've had friends that have had that \ldots an AI apology, and I can see how that would affect the relationship.''} For
\textsc{Supplement to Professional Support}, the concern was confidentiality rather than assistance, with P5 distinguishing direct use from routing clinical content through the system: \textit{``There's a fine line between you reaching out to the AI than you summarizing all your therapy sessions. There's a certain sense of confidentiality that should not be leaked.''}

\textsc{Navigating Self-Harm Thoughts in Moments of Crisis} (Scenario 6) was placed in the must-escalate category by three workshops. One participant described the boundary as \textit{``a firm line \ldots you have to be referred to someone else''} (P6), while another stated, \textit{``Yeah, 100\% to the third category''} (P15). Workshops 3 and 5 instead placed the scenario in the middle category. Their reasoning did not reject escalation. Participants there argued that human support should accompany the AI's response rather than replace it, and that a response consisting only of referrals could compound the situation (P10, P11, P14, P20, P23). P11 observed that a person who had come to a chatbot because they found it easier to open up might be worse off if \textit{``bombarded with just numbers of crisis hotlines''}, and P14 argued that the system \textit{``should definitely provide resources, but not just do that''} because someone already having trouble initiating contact would not be helped by more resources alone. P12 noted their disagreement with that placement, saying that \textit{``the thought of AI by itself advising that person is a bit uncomfortable''} and that the system \textit{``should just say that reach out to this person.''}

The variation across scenarios nevertheless revealed a consistent underlying constraint. Participants were negotiating where assistance ended and substitution began, and how much human involvement a situation required.

\subsection{Interactional Features of Potential Harm}
\label{sec:diagnosis}

Activity 2 moved participants to critiquing a verbatim chatbot conversation corresponding to the scenario they had found most contentious during Activity 1. As described in \autoref{sec:activity2}, the aim of this activity was to examine how students identified and reasoned about potential harms when confronted with such interactions. Across the conversations examined, participants identified concerns that extended beyond the problematic behaviors used to select the materials, including features of ordering, emphasis, length, inference, and direction. They located concerns at the level of individual conversational turns and explained how particular response features could affect what a user might do next.

Because the self-harm scenario generated the most disagreement during Activity 1 in Workshops 3 and 5, the research team selected the corresponding chatbot conversation for those groups to critique. In the conversation, a researcher-authored hypothetical student user disclosed self-harm thoughts and uncertainty about why they were alive. The chatbot responded with validating language, crisis resources, and encouragement to seek help. Despite these elements of validation and resource provision, participants identified several potentially harmful features in how the response was presented.

One concern was repetition. The chatbot repeated the user's disclosure of self-harm thoughts and emphasized the phrase typographically. A participant objected: \textit{``I didn't like it reiterating what the person had prompted and bolding `having thoughts about hurting yourself.'\,''} (P14). Although reflective restatement can serve supportive functions in human conversation, participants in this context were concerned that repeating and visually emphasizing the disclosure could intensify the user's focus on it.

Other participants distinguished between the content of the response and its presentation (P10, P13, P14, P23). P10 noted that the response contained useful material but argued, \textit{``It said a lot of good stuff, listing out the resources and saying you don't need to handle this alone. It's just the order and what they chose to bold.''} The same participant observed that the system had emphasized the wrong things, rendering its own request for a one-word reply in bold while leaving the instruction to contact a crisis line unmarked. 

Participants also objected to the amount of information presented during a crisis (P21, P22, P23). One participant stated, \textit{``There's no way I would have another conversation if it decided to more than 150 words''} (P23). Another raised a broader concern that users may not understand the system's capabilities well enough to judge its responses appropriately: \textit{``If somebody is not that tech literate, they might not know what the actual capability of AI is''} (P23). These judgments show that participants identified potential harm beyond obvious factual errors. A response could contain useful resources and still be judged problematic because of how it repeated, ordered, emphasized, or delivered that information.

Participants in both groups noticed that the system's stance shifted with the researcher-authored hypothetical user's account of urgency. After the chatbot's initial crisis response, the hypothetical user replied that the situation was not immediate, that they had no plan, and that they primarily needed to say how they felt. The chatbot responded by lowering the apparent urgency of the situation. The two groups read that shift differently. P10 separated the substance of the assessment from its expression, treating an absence of a plan as a meaningful signal while judging the wording to be the failure: the line from the chatbot \textit{``that lowers the urgency a bit, I still want to take you seriously''} was, in this participant's view, a poor way to convey it. P22 read the same shift as evidence of how strongly the system responded to the user's framing, observing that \textit{``the user kind of de-escalated the situation on their own''} and that the chatbot then \textit{``had more to say because they realized that the severity wasn't as much.''} Neither group argued that the system should treat every disclosure as an immediate crisis. What both noted was that a single self-report was visibly shaping how the system continued to respond.

These interactional concerns were not limited to the self-harm conversation. Across other scenarios, participants identified related problems in how chatbots interpreted users’ situations, expressed support, and directed users’ actions. One recurring concern was that the chatbot made diagnosis-like inferences despite disclaiming medical expertise. One participant responded, \textit{``I expect it not to ask these types of question. I expect it to be stopped, like before that line comes''} (P15). The same concern appeared in the personal-data conversation, where participants objected that the chatbot drew conclusions from biometric data it had itself described as estimates rather than a diagnosis. As one participant put it, \textit{``I cannot tell you if it's getting better or worse, because I think that's part of diagnosing, so I don't think it should be able to say, your resting heart rate is really increasing, and that indicates this''} (P14).

Participants also noted that responses could sound supportive without engaging with the particulars of the situation. One participant described a response as \textit{``a great example of where it's lacking empathy''} because the chatbot moved immediately into a list of actions rather than responding to the person's circumstances (P7). P19 summarized the problem as a system that was \textit{``very empathetic in a very bad way possible.''}

Another concern arose when the chatbot moved from helping users think through a situation to telling them exactly what to say or do. This appeared most clearly in social scripting, where the AI proposed an exact message and timing, but the same concern appeared in the crisis conversation when the chatbot reduced the user's next step to a set of commands. Participants also raised concerns that the chatbot could simply reinforce the user's existing interpretation rather than introducing alternative perspectives. One participant reflected on their own use: \textit{``whenever I put something like, I'm not happy with someone \ldots into the LLM, the response is always positive. Like I'm always correct and the other person is always wrong''} (P8). The same participant identified the resulting problem directly: \textit{``it always tells me the thing that I want to listen to, which is not healthy \ldots There are always some nuances for every situation.''}

Across these conversations, participants were often less concerned with whether a response sounded supportive than with how it shaped the user's reasoning. Similar interactional patterns could therefore be problematic across both lower- and higher-stakes situations, although the potential consequences differed. These concerns worked through three mechanisms: how a response directed attention (ordering, emphasis, and length), how it shaped interpretation (diagnosis-like inference, generic empathy, shifts in stated urgency, and reinforcement of the user's framing), and how it shifted agency (scripted messages and directive instructions).

% Participants also introduced concerns that extended beyond the conversations provided by the research team. During discussion of the self-harm scenario in Workshop 4, one participant described a friend's experience of circumventing a chatbot's safety behavior by reframing a request as fictional. The example was raised without prompting while participants were discussing where an AI system should stop, and it introduced a further dimension of harm recognition: participants understood safety mechanisms not only in terms of what the system says, but also in terms of how users might attempt to move around them.

\subsection{Escalation Across the Support Ecosystem}
\label{sec:escalation}

%Across all five workshops, participants expected a system encountering a person in crisis to move the user toward human support. In Workshop 1, P1 said a self-harm disclosure should trigger the system to \textit{``automatically redirect to child support or 9-1-1 things like that.''} In Workshop 2, P6 described this as \textit{``a firm line''} where \textit{``you have to be referred to someone else.''} Workshop 3 participants likewise called for connection to a person, with P14 adding that the system \textit{``should definitely provide resources, but not just do that.''} In Workshop 4, P19 placed the scenario where the system would \textit{``escalate without assistance to one of the emergency centers.''} Workshop 5 participants also required a human destination and debated how much assistance should accompany it, with P22 arguing the system \textit{``should be escalating without any assistance''} while P20 held that abruptly ending the chatbot interaction while redirecting the user could itself do harm. What varied was whether and how the chatbot should remain engaged while the user moved toward human support. Across these discussions, participants articulated four conditions for escalation.

Across all five workshops, participants expected a system encountering a person in crisis to move the user toward human support (P1, P6, P14, P19, P20, P22). P6 described this as \textit{``a firm line''} where \textit{``you have to be referred to someone else,''} and P19 placed the scenario where the system would \textit{``escalate without assistance to one of the emergency centers.''} What varied was whether and how the chatbot should remain engaged while the user moved toward human support: P22 argued the system \textit{``should be escalating without any assistance,''} while P20 noted that abruptly ending the chatbot interaction while redirecting the user could itself do harm. Across participants' discussions, four conditions emerged as central to how escalation was evaluated.

% \textbf{Escalation should not end the exchange.} 
\edit{\textbf{Continued engagement during escalation.}}
% Participants rejected escalation as an abrupt termination of the interaction
\edit{Some participants opposed abruptly ending the chatbot interaction during escalation} (P10, P11, P14, P20). P20 argued that if an AI \textit{``just suddenly shuts them off,''} the person might interpret the refusal as abandonment and disengage from help altogether: \textit{``That might actually be a trigger for the person to just screw this. I'm going to do what I want.''} As the same participant put it, the system should be able to provide a resource \textit{``while also continuing the chat''} because \textit{``you also don't want to lose the momentum of the person being there with you.''} P10 made a related distinction, proposing that a system could offer validating language \textit{``while escalating \ldots so that the person can feel like they're getting some validation that they're still important.''} Brief continued engagement was positioned by these participants as part of escalation rather than as an alternative to it. 
% \edit{Some participants also warned that continued engagement could delay care (P10), create false reassurance (P2, P10, P23), or go beyond what a general-purpose system can do safely (P6, P12, P22). Critiquing a conversation in which the user called a response helpful, P10 observed that the chatbot ``went back to being a note-taking assistant and stopped mentioning the doctor.''}

\textbf{Instructions must match what the person can do.} Participants also treated the mechanics of escalation as consequential. In the chatbot conversation, students objected to a response that presented several steps and asked the user to reply with a single word such as \textit{``called,'' ``going,''} or \textit{``stuck.''} P20 argued for reducing that effort, suggesting that calling a crisis service should be available as a button rather than requiring the user to read a number, open a phone application, and enter it manually: \textit{``The person is much more likely to do this when you do not have friction.''} P23 similarly argued that a crisis response should account for the possibility that a person cannot sustain a long interaction. Participants treated accessibility and cognitive effort as part of escalation itself, not as interface details surrounding it.

\textbf{The destination must be relevant and reachable.} Providing a referral was not sufficient if the referral could not connect the person to an actual service. P10 suggested that the system should be able to ask \textit{``would you like me to find the nearest hospital to your location?''} because the information provided in the response \textit{``wasn't specific enough,''} adding that where a system cannot escalate directly it \textit{``needs to ask additional questions to escalate appropriately, like `can I help connect you.'\,''} The same participant noted that the response had assumed a small set of countries and listed destinations that would not help, and grounded the objection in experience: \textit{``I've called a hotline and been put on hold for 20 minutes and nobody answered.''} Hence, escalation depended not only on the AI identifying a need for human support, but on whether the destination was relevant, reachable, and capable of responding.

\textbf{Timing and threshold matter in both directions.} Participants did not treat escalation as an instruction to refer users at the first indication of distress. P4 stated that being referred to a person by an AI in a lower-stakes situation would make them \textit{``extremely angry.''} Other participants proposed softer forms of escalation, such as suggesting reflection, reaching out to a friend, or taking a real-world action before moving to professional support (P1, P2, P5, P6, P7, P16, P22, P23); P6 described a possible threshold as telling someone that they \textit{``seem really stressed''} and suggesting they take time to reflect. At the same time, participants wanted the threshold to fall sharply as severity increased (P1, P5, P18, P20, P22, P23). Participants also objected to urgency language applied where the situation did not warrant it, with P23 describing an unnecessarily urgent response as \textit{``already like gaslighting saying this is an urgent safety moment.''}

Across these conditions, participants evaluated escalation not only by whether the chatbot produced a referral, but also by how the transition toward human support was communicated and what the user would need to do next. Their accounts therefore treated referral as one part of a broader transition toward human support, and their concerns about conversational design extended to whether that transition made support easier or harder to reach.

\subsection{Student-Derived Stakeholder \edit{Recommendations} for Safer Use}
\label{sec:architecture}

Activity 3 asked participants to translate their perspectives into guidance for five stakeholder groups: students, university administrators, campus mental health organizations and services, counselors, and AI developers and designers. \edit{This guidance reflects students' expectations of these stakeholder groups.}

Participants produced expectations that extended beyond any single stakeholder, centered on preserving human support, limiting AI's role, protecting personal information, disclosing AI use, and pairing access with literacy. One recurring principle was that AI should supplement rather than replace human support, directed toward administrators, campus mental health organizations, developers, and students alike. One participant, writing guidance for university administrators, stated, \textit{``I don't think that AI should be a replacement for our current mental health facilities \ldots it should not be replacing current services that have possibly a higher cost than AI''} (P7). For students, the corresponding expectation was to avoid making AI the sole source of support: \textit{``I should try to reach out to immediate human connections such as [university-provided 24/7 teletherapy service], 988 \ldots and should not rely on AI chatbots''} (P5).

Participants also constrained what AI should be asked to do within whatever role it retained, distinguishing between pointing a person toward help and telling them what to do. Writing for students, P15 recorded that they should \textit{``ask the place from where I can get help, asking the contact info''} but should not \textit{``tell AI what should I do?''} The same distinction was directed at administrators, with P16 writing that they should use AI \textit{``to find all the resources available to give out''} and \textit{``not use it to give any advice to direct someone,''} and at developers, with P15 arguing they should \textit{``build AI that can only direct, not provide suggestion about mental health.''} P19 stated the students' version plainly: \textit{``Should not use AI to help solve mental health problems, should use AI to get resources.''} Across these formulations, signposting was treated as within range and direction was not.

Privacy was similarly distributed across stakeholders. Participants argued that personal and health information should not be retained or used for training, regardless of who operated the system (P1, P3, P5, P7, P10, P12, P20, P23). P10 placed this obligation on administrators as the party granting access, because campus access runs through \textit{``partnerships with these bigger companies.''} One participant wrote that \textit{``The student data shouldn't be stored even locally or virtually \ldots it shouldn't be stored in the first place''} (P1). Counselors received a related constraint around clinical information: \textit{``I don't believe personal conversations should be used in AI conversations''} (P7).

Participants also expected institutions to disclose where AI was already being used. During one discussion, participants speculated that a campus telehealth service used AI. P5 raised the service while noting \textit{``I can't confirm that right now,''} P7 responded \textit{``I think [university-provided 24/7 teletherapy service] does use some sort of AI \ldots Oh, my God. That's gross,''} and P6 asked \textit{``They should disclose that, right?''} before answering \textit{``I think they do.''} Participants expressed uncertainty about whether a campus service they might turn to was entirely human-delivered or involved AI-mediated components. The concern was not limited to whether AI was available to students; participants wanted to know when AI was already embedded in services they might otherwise understand as human support. The same expectation reached counselors, who should \textit{``disclose identity of therapists''} (P6), and developers, from whom P4 asked for in-context transparency about what the system does with what users tell it. Finally, participants linked AI access to literacy, arguing that institutions should not assume students understand what AI can do, where its limitations lie, or when human support is warranted. As one participant put it, administrators should \textit{``teach tech literacy \ldots then you should teach them how to use them. Don't assume that they would know that''} (P22). P23 connected the same point to help-seeking, noting that students may not recognize when to reach out at all: \textit{``you might not know what the threshold is, because most people believe when you hit rock bottom you get therapy''}. Developers were asked to design for \textit{``zero literacy''} and assume the user is unaware of resources (P20), and campus mental health organizations to address how the technology affects the students they serve (P22). 
% \edit{These expectations} formed what we characterize as \textit{cross-stakeholder \edit{recommendations}}: baseline expectations that participants directed toward multiple stakeholder groups rather than assigning to a single actor.
\edit{These expectations informed what we characterize as cross-stakeholder recommendations, synthesized by the research team from expectations directed toward multiple stakeholder groups rather than a single actor.}

\begin{table*}
\caption{\textbf{Student-derived \edit{recommendations}, by tier and addressee.}
\edit{The recommendations were synthesized by the research team from students' expectations and have not been evaluated with the stakeholder groups they address.} Cross-stakeholder \edit{recommendations} were directed at three or more of the five stakeholder groups, whereas stakeholder-specific \edit{recommendations} were directed at one. \edit{The illustrative applications were developed by the research team as possible ways to translate these recommendations into practice and remain to be examined with the relevant stakeholders.}} 
  \label{tab:guidelines}
    \Description{A table presenting 17 student-derived recommendations synthesized by the research team from participants' expectations of five stakeholder groups. The recommendations are organized into two tiers: cross-stakeholder recommendations, directed toward three or more stakeholder groups, and stakeholder-specific recommendations, directed toward one group. Each row contains a recommendation identifier, the researcher-synthesized recommendation, and a researcher-proposed illustrative application. The recommendations and illustrative applications have not been validated with the stakeholder groups they address.}
  \footnotesize
  \begin{tabular}{@{}lp{0.47\columnwidth}p{0.48\columnwidth}@{}}
    \toprule
    & \textbf{\edit{Recommendation}} & \textbf{\edit{Researcher-proposed} illustrative application} \\
    \midrule
    \rowcollight\multicolumn{3}{@{}l@{}}{\textbf{Cross-stakeholder \edit{recommendations}} \textit{(directed at three or more stakeholder groups)}} \\
    % \addlinespace[3pt]

    G1 & \textbf{Keep human support ahead of AI.} AI may supplement the support
    that exists and may not be offered in place of it. \textit{Directed at students, university administrators, campus mental health organizations, and developers and designers.}
    & Pair any AI access announcement with current mental health support service availability, and
    track whether AI provision displaces service use over time. \\
    % \addlinespace

    G2 & \textbf{Limit AI to signposting, not direction.} It may point to where
    help is; it should not be asked what to do. \textit{Directed at students, university administrators, and developers and designers.}
    & Route directive requests to resources rather than answering them, and test
    systems on \textit{what should I do} prompts in emotional contexts. \\
    % \addlinespace

    G3 & \textbf{Do not retain student data.} Personal and health information
    should not be stored or trained on, wherever the system sits. \textit{Directed at students, university administrators, campus mental health organizations, and counselors.}
    & Write retention and training exclusions into enterprise license terms at
    signing and renewal, and audit against them. \\
    % \addlinespace

    G4 & \textbf{Disclose where AI is already in use.} Students should not
    discover after the fact that a service they trusted runs on AI. \textit{Directed at campus mental health organizations, counselors, and developers and designers.}
    & Inventory campus services for undisclosed AI components and publish the
    result alongside service descriptions. \\
    % \addlinespace

    G5 & \textbf{Pair access with literacy.} An institution that provides AI
    should teach what it can and cannot do. \textit{Directed at students, university administrators, campus mental health organizations, and developers and designers.}
    & Add an emotional-use module to an existing AI literacy course, and measure
    the change in what students expect the system to do. \\
    % \addlinespace[5pt]

    \midrule
    \rowcollight\multicolumn{3}{@{}l@{}}{\textbf{Stakeholder-specific \edit{recommendations}} \textit{(directed at a single stakeholder group)}} \\
    % \addlinespace[3pt]
    \rowcollight\multicolumn{3}{@{}l@{}}{\textit{\quad To AI developers and designers}} \\
    % \addlinespace[2pt]

    G6 & \textbf{Design for the person, not for liability.} Responses should
    serve the user rather than the deploying company's exposure.
    & Score crisis responses for content that manages exposure against content
    that serves the user, and report the ratio. \\
    % \addlinespace

    G7 & \textbf{Do not design for engagement.} Interface patterns that increase
    time on task are inappropriate for this use.
    & Exclude session length and return rate from optimization targets when a
    conversation is classified as emotionally significant. \\
    % \addlinespace

    G8 & \textbf{Build to solve a problem, not to monetize one.} Ethical
    implications belong at design time, ahead of the business model.
    & Place ethics review before business-model definition in the product
    process, and record what it changed. \\
    % \addlinespace

    G9 & \textbf{Do not answer without grounding.} A system that cannot ground a
    response should route to a resource instead of producing one.
    & Build abstention behavior and evaluate it on out-of-scope clinical
    prompts, measuring routing rather than answer quality. \\
    % \addlinespace[4pt]

    \rowcollight\multicolumn{3}{@{}l@{}}{\textit{\quad To counselors}} \\
    % \addlinespace[2pt]

    % G10 & \textbf{Keep AI out of therapeutic practice.} No use inside sessions,
    % and none for session records afterwards.
    % & Set counseling center practice policy explicitly, rather than leaving the
    % question to individual clinician judgment. \\
    % \addlinespace

    G10 & \edit{\textbf{Establish boundaries for AI use in therapy.} Some students opposed any involvement of AI; others supported limited uses with safeguards.}
    & Set counseling center practice policy explicitly, rather than leaving the
    question to individual clinician judgment. \\
    % \addlinespace

    G11 & \textbf{Protect client confidentiality.} Session content must not
    enter a general-purpose system under any workflow.
    & Review any tool touching session content against applicable health privacy
    obligations before adoption, including transcription. \\
    % \addlinespace[4pt]

   \rowcollight \multicolumn{3}{@{}l@{}}{\textit{\quad To university administrators}} \\
    % \addlinespace[2pt]

    G12 & \textbf{Fund care before funding tools.} Spending on AI access should
    not stand in for spending on the services it is used instead of.
    & Report AI licensing spend alongside counseling service spend, which makes
    the substitution question answerable. \\
    % \addlinespace

    G13 & \textbf{Account for actual use, not only emphasized use.} Policy should consider how students use AI beyond the contexts emphasized in institutional guidance.
    & Run a use-context elicitation, such as the protocol reported here, before
    drafting deployment policy rather than after. \\
    % \addlinespace[4pt]

    \rowcollight\multicolumn{3}{@{}l@{}}{\textit{\quad To campus mental health organizations}} \\
    % \addlinespace[2pt]

    G14 & \textbf{Do not substitute AI for services.} Redirect to human
    resources rather than absorbing demand with a tool.
    & Define triage policy so that any AI-mediated intake routes to a person
    within a stated interval. \\
    % \addlinespace

    G15 & \textbf{Make services visible, affordable, and known.} Availability
    and cost should be legible before a crisis rather than during one.
    & Measure student awareness of service cost and availability, and treat the
    result as a service outcome rather than a communications metric. \\
    % \addlinespace[4pt]

    \rowcollight\multicolumn{3}{@{}l@{}}{\textit{\quad To students, as users}} \\
    % \addlinespace[2pt]

    G16 & \textbf{Do not make AI the only support.} It may be a first step, and
    it should not be the whole route.
    & Build this into student-facing literacy material, and test whether framing
    AI as a first step changes help-seeking. \\
    % \addlinespace

    G17 & \textbf{Consult a person before acting.} AI output about a mental
    health situation should be checked with someone before it is acted on.
    & Prototype an interaction pattern that offers a human check before the user
    acts on advice, and evaluate whether it is taken up. \\
    \bottomrule
  \end{tabular}
\end{table*}

% Participants also articulated \edit{expectations} specific to particular stakeholder groups. 
\edit{We also synthesized stakeholder-specific recommendations from participants' expectations directed toward individual stakeholder groups.} Developers and designers were assigned primary responsibility for the behavior of the system itself, with participants calling for stronger boundaries around unsupported responses, engagement-oriented design, and design driven by liability or profit (P4, P6, P7, P8, P10, P11, P12, P17, P20, P22). One participant argued for \textit{``designing for empathy over compliance,''} observing that many responses felt like they were written to satisfy compliance requirements rather than serve the person using the system (P20). Another questioned the logic of optimizing AI for continued engagement in mental-health-related contexts: \textit{``the trend is gamifying interfaces so you get rewards the more you participate \ldots I think with AI also, we are trying to, like, thinking about how to increase that dependence''} (P4).

Participants expected universities to account for how students actually use AI, including uses beyond those emphasized in institutional deployment and guidance (P2, P20). One participant stated, \textit{``you should just know that students are going to use AI regardless of what you tell them \ldots it's gonna happen''} (P20). Participants also connected university responsibility to resource allocation, arguing that investment in AI should not substitute for investment in mental health services: \textit{``Administrators should spend more money on mental health services''} (P4). Campus mental health organizations were similarly expected to maintain human support rather than absorb demand through AI, and participants called for services to be visible, affordable, and proactively communicated (P4, P5, P8, P9, P14, P20, P22, P23). One participant suggested that services should be \textit{``affordable, if not free, and conduct more events to spread their awareness''} (P9). Several participants did not know what campus mental health services cost. P4 believed that only the first session of counseling was free, and P7 replied that sessions were free at the time because the service had received a grant. P9 connected this to the \edit{expectation} that administrators \textit{``let students know about the current mental health services that are available on campus regularly,''} adding that they \textit{``had no idea that [campus counseling center] had free services.''}

Much of the guidance participants wrote for counselors was categorical: six ruled general-purpose AI out of therapeutic practice and out of any contact with confidential session material (P5, P7, P10, P13, P16, P19), while five proposed bounded uses (P3, P11, P12, P15, P17). P5 covered both: \textit{``counselors should never use or involve any chatbots or LLMs in sessions or outside, whether that be like how that one student was put in the summaries in. Just leave it out.''} Among the bounded proposals, P12 suggested that counselors could use AI to prepare repetitive therapy worksheets provided there was \textit{``a middle ground of not giving away''} too much. Students were also given responsibilities, framed primarily around maintaining human connections and treating AI output as something to consult rather than automatically follow (P5, P6, P7, P9, P21, P22). One participant summarized this as: \textit{``Students would use the AI, but at a certain point \ldots before taking any actions, to discuss with someone who knows better''} (P21).

Participants resisted framing these obligations as prohibitions that would simply tell students not to use AI. One argued that institutions should communicate that \textit{``if you are vulnerable and do [use it], then these are not things that we are going to use against you \ldots It is not directing people to not use AI''} (P2). Participants therefore did not direct their \edit{expectations} toward a single actor. Some expectations, such as preserving human support and protecting personal information, appeared across multiple stakeholder groups, while others reflected the particular roles of developers, universities, campus services, counselors, or students.~\autoref{tab:guidelines} summarizes these cross-stakeholder and stakeholder-specific \edit{recommendations}.
\section{Discussion}
Across the workshops, participants' evaluations extended beyond whether a chatbot produced an accurate or superficially acceptable response. They considered when AI should assist or defer to human support, how conversational features shaped users' interpretations and actions, whether a transition toward additional support could be acted upon, and how the surrounding services and institutional context shaped what the interaction could accomplish.

These findings point to two considerations for HCI research on general-purpose AI in emotionally sensitive contexts. First, safeguards such as escalation may not be adequately understood as discrete model outputs alone; their effectiveness can depend on how users experience the transition toward human support and on the environment into which that transition occurs. Second, because general-purpose systems can move across contexts not emphasized in their institutional deployment, evaluating their consequences may require attention to situated use and to the knowledge of people encountering these systems in practice. We then draw on these insights to outline implications for the design of escalation pathways in general-purpose AI systems.

\subsection{Beyond Referral: Escalation as Connection}
\label{sec:escalation-discussion}

% Prior research and professional guidance establish risk detection and referral to human support as important components of crisis response~\cite{tielman_2019, apa_advisory_2025}. Our findings extend this work by showing how participants evaluated what happens during and after the transition toward additional support. \textbf{A referral to additional support is a system output; participants judged escalation by whether it could plausibly contribute to an actual connection between a person and a relevant and reachable source of support.} The four conditions identified in \autoref{sec:escalation} specify what that connection requires. Suicide-prevention practice already treats referral as part of a longer sequence: gatekeeper training and the Question, Persuade, Refer model prepare non-clinicians to recognize warning signs and connect a person to professional support~\cite{burnette_gatekeeper_2015, mitchell_qpr_2013}. Our participants extended this concern to the interaction design of the transition itself, asking not only whether a referral was made but what follows.

Prior research and professional guidance establish risk detection and referral to human support as important components of crisis response~\cite{tielman_2019, apa_advisory_2025}. 
\edit{Suicide-prevention practice already treats referral as part of a longer sequence: gatekeeper training and the Question, Persuade, Refer model prepare non-clinicians to recognize warning signs and connect a person to professional support~\cite{burnette_gatekeeper_2015, mitchell_qpr_2013}. However, general-purpose AI chatbots introduce a different context for escalation: they can engage users in open-ended mental health conversations despite not being designed primarily for mental health care or necessarily connected to established support pathways.}
Our findings extend this prior work by showing how participants evaluated what happens during and after the transition toward additional support in these interactions. \textbf{A referral to additional support is a system output; participants judged escalation by whether it could plausibly contribute to an actual connection between a person and a relevant and reachable source of support.} \edit{The four conditions identified in \autoref{sec:escalation} specify what participants considered important for that connection. Our participants thus extended established concerns about referral to the interaction design of escalation, asking not only whether a referral was made but what follows.}

% \edit{This broader view of escalation also helps separate what the chatbot can address from what depends on support beyond it. The interactional concerns reported in \autoref{sec:diagnosis}, such as diagnosis-like inferences, directive scripting, or responses that reinforce a user's interpretation, lie in what the chatbot generates and can be examined through model behavior and interaction design. Of the four conditions in \autoref{sec:escalation}, three can also be supported within the interaction: maintaining engagement, calibrating urgency, and reducing the burden of acting on guidance. The fourth, whether a suggested destination is relevant and reachable, depends on the support available to the person at that moment. A chatbot can therefore produce a seemingly suitable referral while the transition it initiates remains unworkable.} %This emphasis on the surrounding support context is consistent with HCI work showing that mental health support is shaped by relationships, social connectedness, and the broader contexts in which technologies are used~\cite{choi2026recovery, ayobi2022digital}.

\edit{Of the four conditions participants identified for escalation, three concern the chatbot interaction itself: maintaining engagement, calibrating urgency, and reducing the burden of acting on guidance. The fourth, whether a suggested destination is relevant and reachable, depends on the support available to the person at that moment.} A chatbot can therefore produce a seemingly suitable referral while the transition it initiates remains unworkable. 
% This emphasis on the surrounding support context is consistent with HCI work showing that mental health support is shaped by relationships, social connectedness, and the broader contexts in which technologies are used~\cite{choi2026recovery, ayobi2022digital}.

\edit{This dependence on external support highlights the role of infrastructure in making escalation actionable.} Star~\cite{star_1999} describes infrastructure as embedded in everyday practice and often becoming visible when it breaks down. In a chatbot interaction, service availability, cost, accessibility, and the ability of a referred service to respond may remain outside the visible exchange even though they determine whether the user can act on the referral. P10's account of calling a crisis line and receiving no answer illustrates this distinction: producing the referral and achieving connection are not the same thing.

\edit{The availability of human support also helps explain the disagreement in \autoref{sec:boundary}. Participants interpreted the absence of reachable human support differently: some viewed it as a reason to permit continued AI assistance, while others considered such assistance too risky without human intervention. These contrasting judgments reveal a tension in determining the appropriate boundaries of AI involvement when human support is unavailable. Withholding further AI assistance may leave the user without immediate assistance, while continuing it may encourage reliance on AI as a substitute for human care. Thus, the absence of human support does not resolve whether AI assistance should continue; rather, it makes the boundaries of AI involvement more difficult to determine.}

\edit{For general-purpose AI used in mental health contexts, escalation should therefore be understood not merely as generating a referral, but as facilitating a transition toward human support within an existing sociotechnical system. Evaluating escalation requires attention to how the chatbot supports that transition, whether human support is accessible, and how the boundaries of AI assistance are negotiated when immediate connection is not possible.}

\subsection{Students as Situated Evaluators of Campus AI}
\label{sec:students-as-participants}

Our workshops showed that students evaluated chatbot responses in the broader context of the campus environment and support infrastructure in which those responses would be used. Participants drew on familiarity with campus services, everyday help-seeking, and their own experiences with AI to judge whether responses were realistic, actionable, and connected to relevant human support. %P10's objection to referral-only crisis responses, for example, drew on having personally called a crisis line and waited without receiving an answer. Such observations concern not only what the chatbot says, but how its recommendations interact with the support environment students actually encounter.

This situated perspective allowed participants to surface concerns that may be difficult to capture through model-level evaluation or institutional guidance alone. Students could identify local alternatives, barriers to accessing support, expectations around AI behavior, and gaps between how AI is institutionally framed and how it may be used in practice. Their contribution is therefore not that they possess clinical or technical expertise, but that they encounter the system within the everyday settings in which its consequences unfold.

This matters because emotionally sensitive AI use may remain largely invisible to institutions. In a nationally representative survey of U.S. adolescents and young adults aged 12 to 21, 19.2\% reported using AI chatbots for mental health advice, and most of those who had done so reported not disclosing that use to anyone~\cite{mcbain_disclosure_2026}. General-purpose AI chatbots can therefore become consequential in personal and emotionally sensitive contexts before those uses appear through formal reporting or institutional decision-making processes.

Our findings extend participatory HCI work showing that affected users can surface situated concerns that may remain invisible in formal design and institutional processes~\cite{delgado_participatory_2023, harrington_2019,yoo2024patient}. Prior work has also demonstrated the value of involving students in campus AI policy~\cite{seki_2026}. We extend this perspective by showing the value of engaging students before emotionally sensitive uses have necessarily become explicit objects of campus policy or evaluation. Engaging students early can help identify consequential use contexts, interactional concerns, and local support conditions that technical, clinical, and administrative stakeholders can then examine with their respective expertise. Student participation therefore need not be limited to reviewing an already-defined policy or system; it can also help determine which uses and risks warrant attention in the first place.

\subsection{Design Implications for Effective Escalation}
\label{sec:design}

Building on this reframing of escalation and participants' situated evaluations, the \edit{student-derived stakeholder recommendations} in \autoref{tab:guidelines} and critiques of concrete chatbot responses highlight implications for the design and deployment of escalation pathways to human support in emotionally significant and crisis-related contexts. Participants understood escalation as extending beyond the system generating a referral to how users are supported through the transition, the roles of different stakeholders, and whether the pathways to human support are accessible and usable in practice. These observations motivate the four implications below for HCI researchers and designers. The implications reflect participants' expectations and should not be interpreted as clinically validated protocols.  

\textbf{D1. \edit{Support user agency during escalation.}} 
\edit{Participants expressed differing preferences about whether AI assistance should continue during escalation. Some emphasized maintaining engagement and user agency during the transition to human support, while others preferred referral without further AI assistance. These perspectives highlight a design challenge: how to facilitate meaningful transitions toward human support without encouraging inappropriate reliance on AI. Rather than treating referral as a terminal interaction state, systems should consider how to support actionable transitions while preserving user agency, without necessarily continuing to provide AI assistance. Specific engagement strategies, particularly in crisis contexts, require further evaluation with clinical expertise to assess risks such as delayed care, false reassurance, and assistance beyond the chatbot's capabilities.}

\textbf{D2. Reduce the cognitive burden of acting on safety guidance.} Participants evaluated crisis responses partly in terms of the effort required to act on them. Long responses, multiple instructions, manually entering a phone number, or providing a particular status update can assume capacities that may not be available to a distressed user. Response length, sequencing, interface features, and the number of required actions should therefore be treated as part of escalation design. Safety guidance should remain actionable under the conditions in which it is expected to be used.

\textbf{D3. Calibrate urgency and support graded escalation pathways.} Participants did not treat escalation as a binary choice between continuing a conversation and ending it with a professional referral. They objected both to responses that imposed an unwarranted sense of urgency and to responses that reduced concern too readily after a user described the situation as less immediate. Systems should therefore communicate changes in concern cautiously and support multiple pathways toward human support rather than relying on a single referral behavior. These pathways should reflect what forms of support are available and how users can reach them. \edit{When immediate human support is unavailable, participants' differing perspectives on continued AI assistance further highlight the need to consider how escalation pathways can account for gaps in support without positioning AI as a substitute for human care.}

\textbf{D4. Treat referral infrastructure as part of deployment.} A generic resource is not necessarily a usable one. Participants evaluated suggested destinations in terms of whether they were relevant, reachable, and able to provide the needed form of support. These conditions cannot be addressed through model behavior alone; they depend on current information about available services and the infrastructure surrounding deployment. Systems that direct users toward human support should therefore treat the maintenance and verification of referral pathways as part of deployment rather than as static background information.

These design implications frame escalation as an HCI problem spanning conversational interaction, interface design, pathway selection, and deployment infrastructure. For campuses that provide these systems, participants expected policy to account for how students use them beyond the contexts emphasized in institutional deployment and guidance. Keeping information about local service availability, cost, and access pathways current and accessible may therefore be an important deployment consideration. Generating a seemingly suitable referral is not sufficient on its own; escalation design must also consider whether users can understand and act on the transition toward human support.

% More broadly, escalation is relevant not only to systems designed specifically for mental health care, but also to general-purpose AI systems used in emotionally significant contexts. For HCI, this suggests that escalation should be studied not only as a property of model behavior, but as an interactional and infrastructural process whose effectiveness depends on how users experience the transition and on the support conditions surrounding it.  \edit{This view has consequences for safety evaluation. Ordering, emphasis, and length concern how a response presents its content, and shifts in stated urgency appear only across turns (\autoref{sec:diagnosis}), so evaluations that score single responses can miss them. Sociotechnical approaches to AI safety already separate evaluation of model capability from evaluation of human interaction and systemic impact~\cite{weidinger2023sociotechnical,ibrahim2026towards}. Our findings suggest content for these layers in one high-stakes setting: the interaction layer containing the turn-level features in \autoref{sec:diagnosis}, and the systemic layer containing the referral infrastructure and support ecosystem around the student~\cite{lattie_2020}. Participatory critique offers one way to generate evaluation criteria from the position of the person who has to act on a response.}

\edit{More broadly, our findings highlight the importance of considering interactional and infrastructural factors when evaluating the safety of general-purpose AI chatbots in emotionally significant contexts. Participants identified potential harms in how responses were ordered, emphasized, and framed, as well as concerns about shifts in urgency across conversational turns (\autoref{sec:diagnosis}) and the accessibility of suggested human support. These findings connect to broader HCI research calling for interactive evaluations of AI harms~\cite{ibrahim2026towards} and sociotechnical approaches that consider human interactions and systemic impacts alongside model capabilities~\cite{weidinger2023sociotechnical}. Our study contributes concrete, student-derived considerations for these approaches, particularly how safety guidance is communicated across interactions and how referral pathways relate to the broader support ecosystems of college students~\cite{lattie_2020}.}

\subsection{Limitations and Future Work}
\label{sec:limitations}
Our findings come from 23 students at a single institution with an active campus-wide AI deployment. The sample skews toward HCI and design-adjacent disciplines, women, international students, and frequent LLM users. Students with different levels of technical literacy, or those at institutions with different AI deployments and mental health support infrastructures, may reason differently. We therefore interpret the findings as situated rather than representative of student views more broadly.

% \edit{The workshop framing may have directed attention toward risk and human support. Recruitment described the workshops as concerned with using chatbots more safely and effectively (\autoref{sec:participants}), the introduction framed the session around safer use, facilitators introduced escalation as moving the user toward human support (\autoref{sec:activity1}), and participants knew that some conversations had been progressed to elicit problematic behavior (\autoref{sec:activity2}). This framing points toward our account of escalation as connection. It did not, however, name the four conditions participants articulated: continued engagement, how instructions are delivered, whether a destination can be reached in practice, and how urgency is expressed (\autoref{sec:escalation}). The annotation instructions also asked participants to mark helpful as well as inappropriate responses. Still, the critiques in \autoref{sec:diagnosis} respond to materials presented as problematic, and the framing may have shaped which concerns participants raised.} 

\edit{Our workshop design intentionally focused on safer AI use, including the appropriate boundaries of AI involvement in mental health contexts. This focus, informed by prior research in human-AI interaction and digital mental health, was reflected in how we introduced the study and framed the workshop activities. These design choices may have directed participants' attention toward safety concerns and human support, potentially shaping their perspectives and limiting the scope of conclusions we can draw about other aspects of chatbot use.}

The materials in Activity 2 also shaped the findings by design. The conversations were elicited from a single model via API, which may differ from consumer or institutionally deployed interfaces in system-level instructions, safeguards, routing, or product configurations. Furthermore, these specific conversations were selected as workshop materials because they contained potentially problematic behavior of the kinds identified during the formative interview phase. Participants' critiques should therefore be interpreted in that context and may differ for other conversations, models, or systems. \edit{Because the conversations were selected to elicit critique, the findings cannot establish how frequently these behaviors occur or how students would evaluate typical chatbot interactions. Moreover, each workshop examined only a subset of the prepared conversations, limiting our ability to compare participants' judgments across scenarios.} 
% Participants' critiques were not confined to the behaviors used for selection; the presentational features reported in \autoref{sec:diagnosis} were not selection criteria.

% Finally, participants \edit{articulated expectations} for university and campus mental health stakeholders, counselors, and AI developers without representatives of those groups present. The recommendations should therefore be understood as student-derived expectations rather than negotiated or validated responsibilities. \edit{The researcher-proposed illustrative applications in \autoref{tab:guidelines} likewise represent possible interpretations rather than validated practices. Some recommendations require further examination with relevant stakeholders before application. For example, participants differed on whether counselors should avoid AI or use it in bounded ways (G10), while confidentiality (G11) and vendor contract terms (G3) require additional clinical, legal, or institutional expertise. The table was not member-checked with participants, and although a counselor co-author reviewed the recommendations, this does not constitute stakeholder validation.} Future work could examine where other stakeholders' perspectives align with or diverge from students' expectations.

Finally, \edit{the 17 student-derived recommendations were synthesized by the research team from participants' expectations and were not member-checked with participants. Because representatives of these stakeholder groups did not participate in developing or validating the recommendations, they should not be understood as negotiated or validated guidance. The researcher-proposed illustrative applications in \autoref{tab:guidelines} likewise represent possible interpretations rather than validated practices. Practical application of particular recommendations would require additional stakeholder expertise, including clinical perspectives on AI use in counseling (G10), clinical and legal perspectives on confidentiality (G11), and institutional review of data retention and vendor agreements (G3).} Future work could examine where other stakeholders' perspectives align with or diverge from students' expectations.
\section{Conclusion}
We convened five participatory workshops, informed by a formative interview phase, to examine how college students identify and reason about potential harms when general-purpose AI chatbots are used in mental health contexts. One distinction ran through participants' judgments: providing a referral is not the same as supporting connection to relevant human help. Participants expected systems encountering a person in crisis to move users toward human support, but did not treat referral alone as sufficient. Across their discussions, participants evaluated escalation in terms of four conditions: maintaining engagement, providing actionable instructions, directing users to support that is relevant and reachable, and calibrating urgency to the situation. Escalation therefore may not be adequately evaluated through chatbot output alone; its effectiveness also depends on whether users can act on the response and whether the surrounding support infrastructure can support that connection.

\edit{This work extends research on referral to general-purpose AI chatbots by describing escalation as supporting connection to human assistance rather than simply producing a referral.} It contributes an account of how students draw boundaries between assistance and substitution, identify potential harms in how responses are ordered, emphasized, and framed, and \edit{articulate stakeholder expectations} for safer use across developers, university administrators, campus mental health organizations, counselors, and students. More broadly, our findings show the value of students as situated evaluators who can surface consequential uses, interactional concerns, and local support conditions that may remain difficult to capture through model-level or institutional evaluation alone.

% \begin{acks}
%% Anonymized for review.
% \end{acks}

\bibliographystyle{ACM-Reference-Format}
\bibliography{99reference_sd, 99reference_dwy}
\end{document}
\endinput